\pdfoutput=1
\documentclass[longauth]{aa}
\let\linenumbers\nolinenumbers

\makeatletter
\newcommand*\aa@nshownauthors{39}
\newcount\aa@cntshown
\def\aa@extracttenauthor#1\aa@nil{%
  \gdef\aa@tenauthors{}\aa@cntshown\z@
  \aa@xauthor#1\aa@nil}
\def\aa@xauthor#1\and#2\aa@nil{%
  \advance\aa@cntshown\@ne
  \ifnum\aa@cntshown<\aa@nshownauthors\relax
    \g@addto@macro\aa@tenauthors{#1\unskip, }%
    \def\aa@next{\aa@xauthor#2\aa@nil}%
  \else
    \g@addto@macro\aa@tenauthors{#1\unskip}%
    \let\aa@next\relax
  \fi
  \aa@next}
\makeatother

\usepackage{graphicx}
\usepackage{txfonts}
\usepackage{lipsum}
\usepackage{subcaption}         
\usepackage{lscape}             
\usepackage{placeins}           
                                
\usepackage{natbib}
\bibpunct{(}{)}{;}{a}{}{,}
\usepackage{hyperref}
\usepackage{xcolor}

\definecolor{softcyan}{RGB}{35,125,140}
\hypersetup{colorlinks=true,citecolor=softcyan,
            urlcolor=softcyan,linkcolor=black}

\def\f{{Fig.~}}

\def\ff{{Figure~}}

\def\s{{Sect.~}}

\def\t{{Table~}}

\def\kpc{{\rm~kpc}}

\begin{document}

   \title{The Galactic Archaeology Low-Resolution Disc Survey of WEAVE}

   \subtitle{First results from Science Verification in the Galactic anticentre}

%
%
%

\author{Marc del Alc\'azar-Juli\`a\inst{1,2,3}\corrauth{mdelalju@fqa.ub.edu}
        \and Tetsuro Asano\inst{1,2,3}
        \and Bharat Bhatt\inst{4}
        \and Teresa Antoja\inst{1,2,3}
        \and Benoit Famaey\inst{4}
        \and Merc\`e Romero-G\'omez\inst{1,2,3}
        \and Arnaud Siebert\inst{4}
        \and Payel Das\inst{5}
        \and Friedrich Anders\inst{1,2,3}
        \and Borja Anguiano\inst{6}
        \and Carine Babusiaux\inst{7}
        \and Valeria Broccolato\inst{4}
        \and Francesca Figueras\inst{1,2,3}
        \and Oscar Gonzalez\inst{8}
        \and Yassin R. Khalil\inst{9}
        \and Olivier Marchal\inst{4}
        \and Giacomo Monari\inst{4}
        \and Pau Ramos\inst{10}
        \and Guillaume F. Thomas\inst{11,12}
        \and Georges Kordopatis\inst{13}
        \and J. Alfonso L. Aguerri\inst{12,11}
        \and Anke Ardern-Arentsen\inst{5,14}
        \and Giuseppina Battaglia\inst{12,11}
        \and Thomas Bensby\inst{15}
        \and Ricardo Carrera\inst{16,17}
        \and Gavin B. Dalton\inst{18,19}
        \and Janet Drew\inst{20,21}
        \and Kenneth J. Duncan\inst{22}
        \and Sofia Feltzing\inst{23}
        \and Diane K. Feuillet\inst{24}
        \and Emanuel Gafton\inst{25}
        \and Thomas Hajnik\inst{14}
        \and Vanessa Hill\inst{13}
        \and Sarah Hughes\inst{26}
        \and Shoko Jin\inst{18}
        \and Ian J. Lewis\inst{18}
        \and Alireza Molaeinezhad\inst{14}
        \and Maria Mongui\'o\inst{27,2}
        \and Rub\'en S\'anchez-Janssen\inst{28,12,22}
        \and Scott C. Trager\inst{29}
        }

\institute{Departament de F\'{\i}sica Qu\`antica i Astrof\'{\i}sica (FQA), Universitat de Barcelona (UB), Mart\'{\i} i Franqu\`es, 1, 08028 Barcelona, Spain
   \and Institut de Ci\`encies del Cosmos (ICCUB), Universitat de Barcelona (UB), Mart\'{\i} i Franqu\`es, 1, 08028 Barcelona, Spain
   \and Institut d'Estudis Espacials de Catalunya (IEEC), Edifici RDIT, Campus UPC, 08860 Castelldefels (Barcelona), Spain
   \and Universit\'e de Strasbourg, CNRS, Observatoire astronomique de Strasbourg, UMR 7550, 67000 Strasbourg, France
   \and School of Mathematics and Physics, University of Surrey, Guildford, Surrey, GU2 7XH, UK
   \and Centro de Estudios de F\'{\i}sica del Cosmos de Arag\'on (CEFCA), Plaza San Juan 1, 44001 Teruel, Spain
   \and Universit\'e Grenoble Alpes, CNRS, IPAG, 38000 Grenoble, France
   \and UK Astronomy Technology Centre, Royal Observatory, Blackford Hill, Edinburgh EH9 3HJ, UK
   \and Dipartimento di Fisica e Astronomia, Universit\`a degli Studi di Firenze, Via G.\ Sansone 1, I-50019 Sesto Fiorentino, Italy
   \and National Astronomical Observatory of Japan, 2-21-1 Osawa, Mitaka, Tokyo 181-8588, Japan
   \and Universidad de La Laguna, Dpto.\ Astrof\'{\i}sica, E-38206 La Laguna, Tenerife, Spain
   \and Instituto de Astrof\'{\i}sica de Canarias, E-38205 La Laguna, Tenerife, Spain
   \and Universit\'e C\^ote d'Azur, Observatoire de la C\^ote d'Azur, CNRS, Laboratoire Lagrange, 06000 Nice, France
   \and Institute of Astronomy, University of Cambridge, Madingley Road, Cambridge CB3 0HA, UK
   \and Division of Astrophysics, Department of Physics, Lund University, Box 118, SE-221\,00 Lund, Sweden
   \and INAF - Osservatorio Astronomico di Padova, vicolo dell'Osservatorio 5, 35122 Padova, Italy
   \and INAF - Osservatorio di Astrofisica e Fisica dello Spazio, via P. Gobetti 93/3, 40129 Bologna, Italy
   \and Department of Physics, University of Oxford, Keble Road, Oxford OX1 3RH, UK
   \and RAL Space, Rutherford Appleton Laboratory, STFC, UKRI, Harwell Campus, Oxfordshire, OX11 0QX, UK
   \and Centre for Astrophysics Research, University of Hertfordshire, Hatfield, Hertfordshire AL10 9AB, UK
   \and Department of Physics and Astronomy, University College London, Gower Street, London WC1E 6BT, UK
   \and Institute for Astronomy, University of Edinburgh, Royal Observatory, Blackford Hill, Edinburgh, EH9 3HJ, UK
   \and Lund Observatory, Department of Earth and Environmental Sciences, S\"olvegatan 12, SE-223\,62 Lund, Sweden
   \and Observational Astrophysics, Department of Physics and Astronomy, Uppsala University, Box 516, SE-751\,20 Uppsala, Sweden
   \and Institute for Astronomy, University of Hawaii, 2680 Woodlawn Drive, Honolulu, HI 96822, USA
   \and Department of Physics and Kavli Institute for Astrophysics and Space Research, Massachusetts Institute of Technology, Cambridge, MA 02139, USA
   \and Dribia Data Research S.L., Passeig de Gr\`acia, 55, 3r 3a, 08007 Barcelona
   \and Isaac Newton Group of Telescopes, Apartado 321, E-38700 Santa Cruz de la Palma, Tenerife, Spain
   \and Kapteyn Astronomical Institute, University of Groningen, Postbus 800, 9700 AV Groningen, The Netherlands
   }

   \date{Received September 30, 20XX}

\abstract
   {The WEAVE Galactic Archaeology Low-Resolution Disc Survey (GA-LRdisc) has been designed to provide radial velocities, atmospheric parameters, metallicities and $\alpha$-abundances for about one million giant stars within the Milky Way disc.}
   {We present the first GA-LRdisc data, obtained during the Science Verification (SV) phase in 9 fields towards the Galactic anticentre.}
   {We characterise the signal-to-noise ratios and uncertainties of the $R \sim 5000$ spectra of 6075 stars with $14<G<18$, and validate radial velocities and atmospheric parameters against \textit{Gaia} DR3 RVS, APOGEE DR17 and LAMOST DR12. We also map the chemistry and the $R$--$V_\phi$ plane of the SV sample out to $R \sim 18$--$20$~kpc.}
   {WEAVE radial velocities are fully consistent with RVS, with a minimal offset of $0.22 \,\mathrm{km \,  s^{-1}}$ and typical uncertainties at the km~s$^{-1}$ level. The sample reaches magnitudes as deep as $G \sim 18$, which no other survey reaches in the anticentre direction. The $R$--$V_\phi$ plane of the SV sample points to a  metal-poor negative-$V_R$ ridge extending from $V_\phi \sim 240$~km~s$^{-1}$ at $R \sim 13$-14~kpc to $\sim 200$~km~s$^{-1}$ at $R \sim 18$--20~kpc. Such a ridge is qualitatively consistent with expectations for an outer disc disturbed by an interaction with a dwarf galaxy. It is also predicted by a recent non-axisymmetric model fitted to \textit{Gaia} DR3 data at much smaller radii, through its outer $m=2$ spiral mode, possibly seeded by an external perturbation of the outer disc. We measure a shallow radial metallicity gradient of $-0.051\pm0.003$\,dex\,kpc$^{-1}$ over $10\le R\le18$\,kpc, with a large intrinsic scatter ($\approx0.14$\,dex) and no significant vertical gradient up to $|z|\approx1$\,kpc. We find an excess of metal-rich stars at all radii, potentially radially migrated stars from the inner disc.}
   {SV data from the WEAVE GA-LRdisc survey demonstrate that WEAVE can map the chemo-kinematics of the distant Galactic disc and reveal a kinematic substructure in the outer disc, which will need to be confirmed with future datasets.}

\keywords{Galaxy: general -- Galaxy: kinematics and dynamics -- Galaxy: structure -- Galaxy: evolution -- Galaxy: disc}
               
\maketitle


\section{Introduction}\label{sec:intro}

WEAVE is a wide-field multiplexed spectroscopic survey facility at the William Herschel Telescope (WHT; \citealt{Jin2024}). Its dual-arm spectrograph covers 366--606\,nm (blue arm) and 579--959\,nm (red arm) simultaneously in the low-resolution (LR) mode, with a nominal resolving power of $R\sim5000$ \citep{Jin2024}. In practice, the resolution varies strongly with wavelength, being $R\sim3500$ in the blue arm and $R\sim5500$ in the red arm at the centre of each detector (Ardern-Arentsen et al. in prep.). The WEAVE Galactic Archaeology (GA) survey is one of its core science programmes. Its primary goal is to complement the astrometric (and spectroscopic) information provided by the {\it Gaia} mission \citep{GaiaCollaboration2016} with large-scale spectroscopic observations from the ground, enabling chemo-dynamical studies of the Milky Way across all major stellar populations. The GA survey combines low- and high-resolution spectroscopy, with different observing strategies and selection functions, classified into sub-surveys (low-resolution disc survey, high-latitude low-resolution survey, high-resolution chemo-dynamical survey, and open clusters survey) in order to obtain radial velocities, stellar atmospheric parameters, and chemical abundances, covering thus the Milky Way disc and its halo. 

The WEAVE GA low-resolution disc survey (GA-LRdisc, \citealt{Famaey2016}) is specifically designed to investigate the dynamical structure and evolution of the Galactic disc.
The sub-survey targets about one million stars distributed over several hundred lines of sight concentrated at low Galactic latitudes, providing quasi-continuous spatial coverage within the disc in the Northern hemisphere. It was designed to complement the Radial Velocity Spectrometer (RVS) data from {\it Gaia} \citep{Cropper2018}, which measures line-of-sight velocities down to $G_{RVS}\approx12$ in {\it Gaia} DR2 \citep{Katz2019} and $G_{RVS}\approx14$ in {\it Gaia} DR3, and will reach $G_{RVS}\approx16$ in {\it Gaia} DR4 \citep{Katz2023}. GA-LRdisc will remain deeper than {\it Gaia} DR4 and DR5 ($G - G_{RVS} \approx 1.1$ for giants with $G - G_{RP}\sim 0.8$ following \citealt{Sartoretti2023}, so $G_{RVS}=16.0$ is equivalent to $G=17.1$), and offers a much broader wavelength coverage compared to the Gaia RVS, which spans the \ion{Ca}{ii} triplet range of 845 to 872 nm. By combining accurate radial velocities from WEAVE with {\it Gaia} astrometry, the survey will deliver six-dimensional phase-space information over a large volume of the Galaxy. This survey is part of the broader international effort to complement the astrometric revolution brought by {\it Gaia} with large-scale ground-based spectroscopy, alongside major programmes such as RAVE \citep{Steinmetz2006}, the {\it Gaia}-ESO survey \citep{Randich2022}, APOGEE \citep{Majewski2017}, LAMOST \citep{Cui2012}, GALAH \citep{DeSilva2015}, 4MOST \citep{deJong2019}, and SDSS-based Galactic structure programmes (e.g. \citealt{Zari2025, Kollmeier2026}). 

This article presents the first GA-LRdisc data, obtained between January and March 2026 as part of the Science Verification (SV) phase of WEAVE's multi-object spectroscopy (MOS) mode. The observations targeted several fields close to the Galactic anticentre, where WEAVE is expected to provide some of its most distinctive scientific contributions beyond the reach of the current {\it Gaia} RVS sample. The SV observations were designed to validate the whole survey strategy and performance and to provide an early demonstration of the survey’s potential for Galactic chemo-kinematics. 

The article is structured as follows. In \s\ref{sec:LRDisc} we give a brief overview of the GA-LRdisc sub-survey, including its scientific goals, planned footprint, and general target selection. \s\ref{sec:SVdata} describes the SV data used in this work, how they were processed, and the complementary data we used or derived, such as new distances using the information from the measured spectra. In \s\ref{sec:quality} we assess the quality of the data. We include some example spectra, we analyse the quality of the radial velocities and of the derived physical parameters, we verify the performance of the selection function, and we give a comparison with external datasets. As a first scientific exploration, in \s\ref{sec:results}, we study the chemical properties of the sample, namely the radial and vertical metallicity gradients and the distribution in the [M/H]--[$\alpha$/M] plane, and we search for kinematic substructures in the $R$--$V_\phi$ plane out to Galactocentric radii well beyond the region in which ridges could be identified with {\it Gaia} DR3 (e.g. \citealt{GaiaCollaboration2021Antoja}). We also compare the kinematic results with a backward-integration model of the Galactic disc including a bar and spiral arms \citep{Khalil2025}, and with $N$-body simulations of a disc perturbed by a dwarf-galaxy impact \citep{Asano2025}. We conclude the paper in \s\ref{sec:conclusions} with an outlook on future WEAVE GA-LRdisc observations.


\section{The WEAVE GA-LRdisc sub-survey}\label{sec:LRDisc}

The goals of the LRdisc sub-survey of GA are: 1) Understand the general structure of the disc, 2) Constrain the nature and dynamics of the bar and spiral arms, 3) Study secular and chemical evolution, including radial migration, and 4) Study external perturbations and disequilibria in the disc. The original footprint of the sub-survey, target selection and scientific goals are described in \citet{Famaey2016} and we provide a summary below. 

 \begin{figure}
     \centering       
        \includegraphics[width=0.4\textwidth]{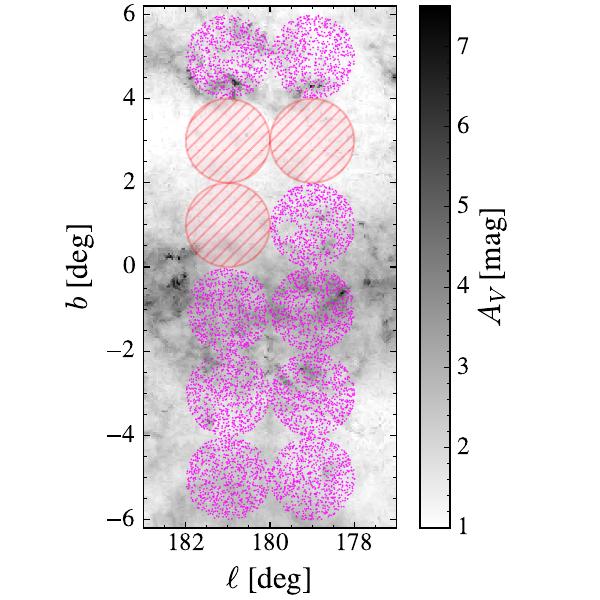}
       \caption{Sky map of stars observed during the SV phase. Hatched circles indicate the SV fields that were not observed. The background shows the extinction map of \citet{Green2019} at a distance of 7 kpc from the Sun.}
          \label{fig:fields}
 \end{figure}
 
 The GA-LRdisc footprint is designed to probe the inner and outer regions of the Milky Way disc. The survey comprises approximately 500 individual lines of sight distributed at very low Galactic latitudes (maximum latitude $|b|=6$ or $10\deg$ depending on longitude $\ell$). Fields in the inner and intermediate Galaxy ($20^\circ < \ell < 135^\circ$) trace the bar ends and the major spiral arms \citep[e.g.][]{Bland-Hawthorn2016}, enabling, for instance, studies of resonance signatures, non-circular motions, and the dynamical response of stellar populations to the bar--spiral structure \citep[e.g.][]{Siebert2011,Antoja2014,Katz2018,Monari2019,Hunt2025,Khalil2025}. Fields in the outer Galaxy ($135^\circ < \ell < 225^\circ$) explore the disc outskirts and regions where signatures of past and ongoing satellite interactions, warp, and bending modes are expected to be strongest \citep[e.g.][]{Momany2006,Gomez2013,Xu2015,Antoja2018,Laporte2018,Schoenrich2018,RomeroGomez2019}. 

The GA-LRdisc target selection is designed to maximise the number of stars with 6D phase space coordinates (complementing {\it Gaia}) at large but reliable distances, while maintaining a simple and well-defined selection function. The survey primarily targets red-clump stars in the inner disc (where there are many of them so as to fill all fibres of the spectrograph even with multiple pointings in the same field), complemented by red-giant stars in the outer disc parts (where red-clump stars are not numerous enough). These populations offer several advantages for our science goals: they are intrinsically luminous, numerous throughout the disc, and observable over large distances even in regions affected by substantial interstellar extinction. The original candidate targets are selected using a combination of photometric information from Pan-STARRS1 \citep{Chambers2016} and photometric and astrometric constraints from {\it Gaia} DR2 \citep{GaiaCollaboration2018}. The nominal magnitude range is approximately $15<r<19$ in the inner disc and $14<G<18$ in the outer disc, allowing the survey to probe a large Galactic volume.
 The SV data used here belong to this initial selection of outer-disc targets.

We note, however, that the target selection, footprint design, and observing strategy described above should be regarded as provisional. The ongoing commissioning and SV phases are providing feedback on the achievable signal-to-noise ratios, performance of the target selection, and  scientific return, which we will use to further optimise the GA-LRdisc design. Moreover, given the improvements expected in {\it Gaia} DR4, the WEAVE GA-LRdisc strategy, originally based on the previous releases, may be revised to potentially favour a deeper and more distant target sample.

The GA-LRdisc includes some overlap with other spectroscopic surveys and with \emph{Gaia}, providing opportunities for cross-calibration and joint analyses. Compared to the APOGEE survey described in \citet{Majewski2017} and \citet{Abdurrouf2022}, the WEAVE GA-LRdisc sub-survey probes similar disc populations but in the optical regime, while extending the available spectroscopic coverage in the northern hemisphere in a more continuous way. Concurrently, SDSS-V's Milky Way Mapper (MWM, \citealt{Meszaros2025, Kollmeier2026}) vastly improves upon the original APOGEE coverage by transitioning into a dual-hemisphere survey, down to a limit of $H<11$ (extending to $H<13$ for specific subprograms), thus targeting intrinsically brighter giants compared to those of the WEAVE GA-LRdisc\footnote{Note that 2MASS limiting magnitudes of $H<11$ and $H<13$ correspond to \emph{Gaia} $G$ magnitudes around 13.5 and 15.5, respectively, considering a giant with $G_{BP}-G_{RP}\sim 1.5$ and using Table C.2 in \cite{Riello2021}.}. The overlap with LAMOST \citep{Cui2012, Zhao2012} is especially relevant, since both surveys cover large areas of the northern Galactic disc. Within the LAMOST Experiment for Galactic Understanding and Exploration \citep[LEGUE,][]{Deng2012}, the LAMOST Spectroscopic Survey of the Galactic Anti-centre \citep[LSS-GAC,][]{Liu2014, Yuan2015} targeted stars at low-resolution (LR, $R\sim1800$) over an area of about 3400\,deg$^2$ at $150^\circ<\ell<210^\circ$ and $|b|<30^\circ$, which includes the low-latitude anticentre fields of the GA-LRdisc. Additional anticentre stars were observed in later LR programmes and in the LAMOST medium-resolution survey \citep[MR, $R\sim7500$,][]{Liu2020}. The large sky area covered by both WEAVE GA-LRdisc and LAMOST allows detailed comparisons between them. Likewise, the survey is complementary to the southern 4MOST Galactic surveys \citep{deJong2019, Chiappini2019, Bensby2019}.

\section{GA-LRdisc Science Verification data}\label{sec:SVdata}

\subsection{Footprint and target selection}\label{subsec:foorprinttarget}

The SV observations were designed to provide an end-to-end validation of the WEAVE GA-LRdisc sub-survey strategy, including target selection and the possible contamination by dwarf stars, the sampled distances, the radial-velocity performance, the stellar-parameter determination under realistic observing conditions, the comparison with external datasets and finally the scientific capabilities of the survey through studies of Galactic chemo-kinematics.

For the SV campaign during the trimestre 2026A1, we intended to observe 12 fields around the Galactic anticentre, placed symmetrically in $\ell$ and $b$ and selected in a homogeneous way. Due to weather and operational constraints, only nine fields could be observed successfully. 
Figure \ref{fig:fields} shows the distribution of our SV observations in Galactic coordinates. The number of target stars observed in each field, along with typical signal-to-noise ratios and radial-velocity uncertainties, is given in Table \ref{table:1}.

\begin{table}
\caption{Observing block (OB) ID, Galactic longitude ($\ell$) and latitude ($b$), number of target stars observed ($N_\star$; 6075 in total), median S/N in the blue ($S/N_{\text{B}}$) and red ($S/N_{\text{R}}$) arm wavelength ranges, and median radial velocity errors in km s$^{-1}$ ($\sigma_{RV}$).}                 
\label{table:1}    
\centering                        
\begin{tabular}{c c c c c c c c }      
\hline\hline               
ID & $\ell$ & $b$ & $N_\star$ & $S/N_{\text{B}}$ & $S/N_{\text{R}}$ & $\sigma_{RV}$ \\ 
\hline                      
   22072 & 181 & +5 & 631 & 7.2 & 20.4 & 1.50 \\ 
   22073 & 179 & -3 & 720 & 5.6 & 19.7 & 1.41 \\ 
   22075 & 179 & -5 & 693 & 7.8 & 26.5 & 1.07 \\ 
   22078 & 181 & -1 & 676 & 6.0 & 25.1 & 1.30 \\ 
   22079 & 181 & -3 & 687 & 5.4 & 17.1 & 1.83 \\ 
   22081 & 179 & +5 & 631 & 5.0 & 11.9 & 2.15 \\ 
   22082 & 181 & -5 & 695 & 5.9 & 22.9 & 1.22 \\ 
   23653 & 179 & -1 & 687 & 3.7 & 19.3 & 1.45 \\ 
   23674 & 179 & +1 & 655 & 8.4 & 20.6 & 1.57 \\ 
\hline                                  
\end{tabular}
\end{table}

We selected giant stars with $14 < G < 18$ using data from {\it Gaia} DR2. Using Gaia DR3 instead of DR2 would change the selection only marginally (e.g. just a few stars fall outside the selection region). To avoid overly hot stars, we applied a colour cut of $G-G_{RP}>0.5 + 0.2 A_0$, with $A_0$ being the median extinction in the field, and set a limiting absolute magnitude of $M_{G{\rm lim}}=1$. The extinction is taken as the median value from the \citet{Green2019} map; since the true distance is unknown, for each star we use the zero-point-corrected \emph{Gaia} DR2 parallax $\tilde{\varpi}=\varpi+0.03$ \citep{Lindegren2018}. Beyond the maximum distance covered by the Green map, we adopt the Schlegel map \citep{Schlegel1998}. 
We cleaned the sample to retain only targets with proper astrometry and photometry (e.g. $\mathrm{RUWE}<1.4$, $\tilde{\varpi} + 3 \sigma_\varpi >0$, and $(G_{BP}-G_{RP})_{\mathrm{excess\, factor}} < 1.3+0.06 (G_{BP}-G_{RP})^2$). The selection function is then simply:

$$\tilde{\varpi} < 1000\cdot 10^{0.2\left(M_{G{\rm lim}} + 0.8\,A_0 - 5 - G\right)},$$
with $\tilde{\varpi}$ in mas and where $A_0$ denotes the adopted extinction estimate at $(\tilde{\varpi} - 2\sigma_{\varpi})$. 

 \begin{figure}
        \includegraphics[width=0.45\textwidth]{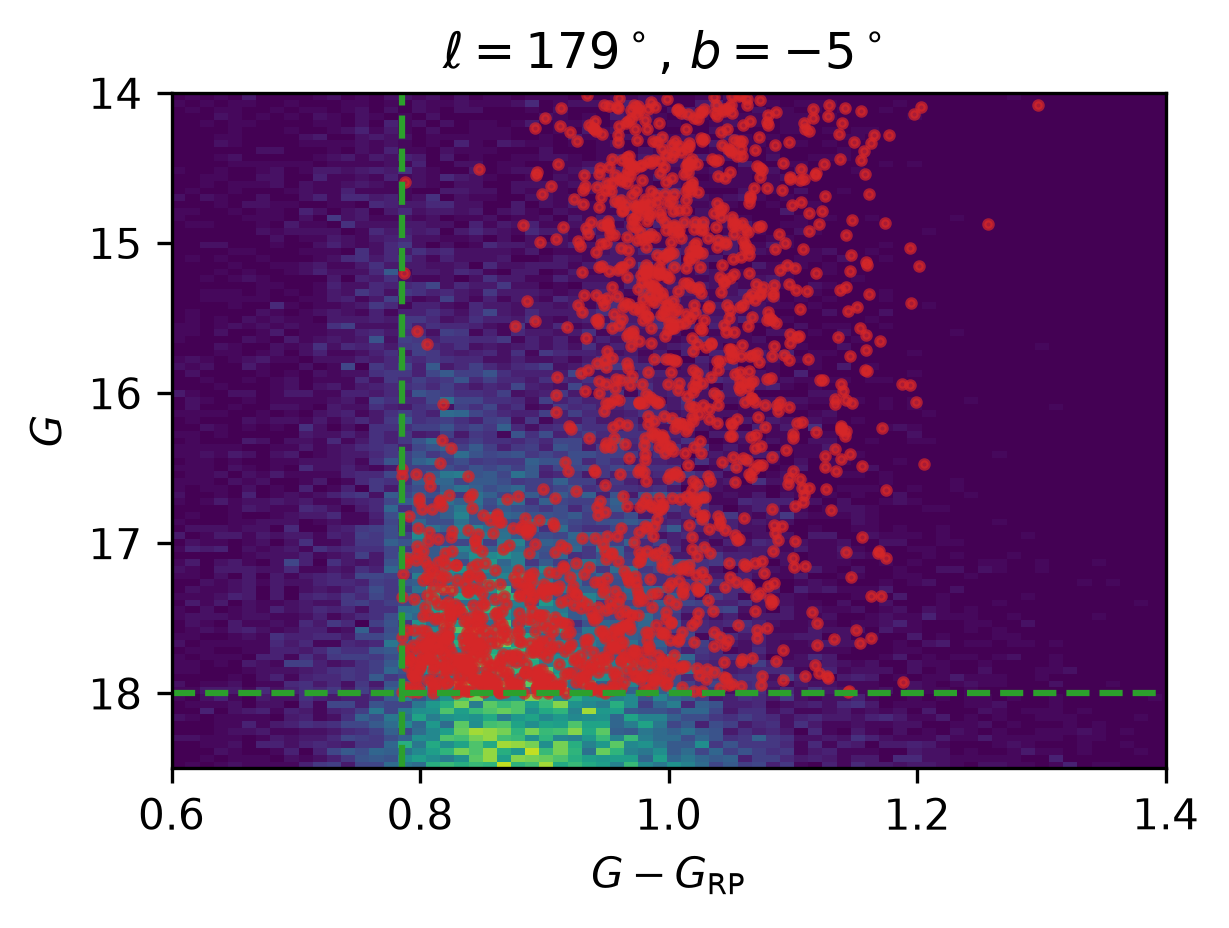}
       \caption{{\it Gaia} DR2 colour-magnitude distribution of the targets in OB 22075 ($\ell=179^\circ$, $b=-5^\circ$). The background colour shows the number density of {\it Gaia} stars per colour-magnitude bin. The horizontal and vertical lines indicate the $G$ magnitude cut of the outer-disc selection and the blue cut to remove hot blue foreground dwarf stars, respectively.}
          \label{fig:cmd}
 \end{figure}

Extending the magnitude limit towards fainter stars would increase the survey volume, but would yield higher contamination by nearby dwarf stars, particularly in regions of large extinction and parallax uncertainty. The adopted magnitude range is therefore a compromise between depth and sample purity at the SV stage. All this is further assessed through cross-matching with distance and astrophysical parameter estimates in Sect. \ref{subsec:distances}. Finally, the resulting target densities comfortably exceed the multiplexing requirements of WEAVE,  
 allowing flexibility in the final fibre-allocation.

As an example, the target selection for the outer-disc observing block (OB) 22075 ($\ell = 179^{\circ}$, $b = -5^{\circ}$) is summarised in Fig.~\ref{fig:cmd}. We can see that targets are selected with $G < 18$ and, in this field, $G - G_{RP} \gtrsim 0.8$ in the \textit{Gaia} DR2 colour--magnitude diagram, the colour cut being intended to remove foreground dwarf stars. However, the measured spectroscopic stellar parameters show that this selection is far from clean (\s\ref{subsec:target}).


\subsection{Data processing}\label{subsec:processing} 

 \begin{figure}
       \includegraphics[width=0.45\textwidth]{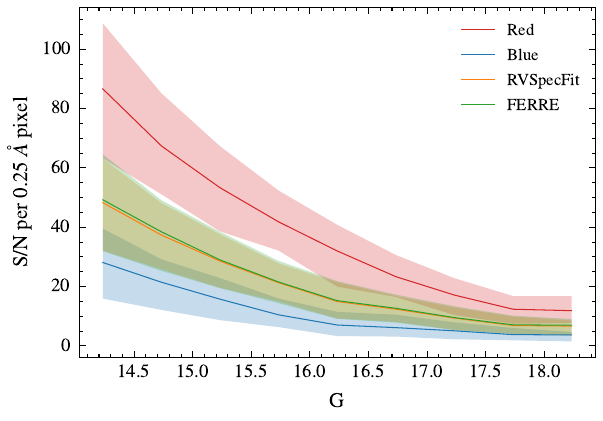}
       \caption{Median (solid line) and 16th and 84th percentiles (shades) of the signal-to-noise ratio as a function of {\it Gaia} $G$ magnitude for the red and blue arms, and for the wavelength ranges used by RVSpecFit and FERRE pipelines (orange and green solid lines and shades). In all cases, the S/N was computed as the mean S/N per 0.25~\AA\ pixels over the whole set of observed targets.}
        \label{fig:snr_vs_gmag}
 \end{figure}

The SV data were processed with the standard WEAVE pipeline, as described below. In the nominal survey mode, WEAVE takes 3$\times$17-min single observations per field. We use the stacked data obtained by adding the three single exposures. Raw data are processed by the Core Processing System (CPS; \citealt{Walton2014}) to remove instrumental signatures and to calibrate wavelength and flux scales. Sky subtraction is performed in this step using about 100 fibres allocated to sky positions in each OB. The output of CPS is the flux-calibrated spectra for the blue and red arms (see Sect. \ref{subsec:spectra}), also called L1 data. In the next step, the L1 data are transferred and processed by the Advanced Processing System (APS, PyAPS, \citealt{Molaeinezhad2026}, Hajnik et al. in prep.), which uses a per-fibre line spread function in its stellar modules, accounting for the variation of the resolution with wavelength and fibre position, following the method outlined in Ardern-Arentsen et al. (in prep.). It analyses together blue and red spectra to obtain astrophysical parameters (radial velocities, effective temperatures, surface gravities, projected rotational velocities, metallicities, alpha abundances, and microturbulences) using the FERRE \citep{Allende2006} and RVSpecFit \citep{Koposov2019} codes. The products of this second phase are called L2 data. 

The RVSpecFit and FERRE pipelines successfully ran over the 6075 SV targets with L1 spectra. We show in Fig. \ref{fig:snr_vs_gmag} the median signal-to-noise ratio (S/N) of our SV data provided by CPS for the blue and red arms, together with the S/N computed by APS for the wavelength ranges used by RVSpecFit and FERRE to derive the astrophysical parameters. We see that the S/N is strongly dependent on the wavelength range, giving two to three times more signal in the redder part of the spectra than in the bluer for the GA-LRdisc SV targets. FERRE and RVSpecFit fit both arms simultaneously, so their S/N combines both arms. S/N from RVSpecFit is the mean of the per-arm S/N values, while S/N from FERRE is the median S/N over the pixels of  both arms. This explains why the reported S/N falls between both curves in Fig.~\ref{fig:snr_vs_gmag}. We note that the behaviour shown in Fig. \ref{fig:snr_vs_gmag} corresponds to data taken with an earlier instrument configuration and processed with pipelines that are still under development, and it may therefore change in the future.

The formal uncertainties provided by the current version of the APS pipelines underestimate the actual measurement scatter. We therefore calibrated them with the simple relation
\begin{equation}
    \sigma_{\rm cal} = \sqrt{\left(f\,\sigma\right)^2 + s^2},
    \label{eq:errcal}
\end{equation}
where $\sigma$ is the formal uncertainty, $f$ a scaling factor, and $s$ an error floor, derived independently for each parameter. To determine them, we used stars observed in two or more different OBs, all with S/N$>5$, and fitted each of their spectra separately with FERRE. Since each star is the same in all its OBs, the differences between its results should reflect measurement scatter alone. For each parameter, we then fitted $f$ and $s$ by maximum likelihood over all these stars, leaving the true value of each star free. In this way, the calibrated uncertainties of the individual spectra are consistent with the observed differences between them. We followed the same approach for the RVSpecFit radial velocities. The resulting coefficients are listed in Table~\ref{tab:errcal}. We checked the calibration on stars not used in the fit and found that the calibrated uncertainties match the observed scatter at all S/N. These calibrated uncertainties describe the internal precision of the measurements. They do not include systematic errors and should therefore not be interpreted as accuracies. This calibration was provided by T. Hajnik (priv. comm.) and is not yet part of the APS, whose final treatment of the uncertainties is still under development (Hajnik et al. in prep.). It should therefore be regarded as a preliminary estimate. We use these calibrated uncertainties throughout this paper.

\begin{table}
\caption{Coefficients of the uncertainty calibration (Eq.~\ref{eq:errcal}) and number of stars with repeated observations used to derive them ($N_\star$).}
\label{tab:errcal}
\centering
\begin{tabular}{lccr}
\hline\hline
Parameter & $f$ & $s$ & $N_\star$ \\
\hline
$RV$ (km\,s$^{-1}$) & $1.51\pm0.57$ & $0.81\pm0.16$   & 405 \\
$T_{\rm eff}$ (K)            & $2.54\pm0.17$ & $21.5\pm2.3$    & 433 \\
$\log g$ (dex)               & $1.86\pm0.18$ & $0.037\pm0.007$ & 337 \\
{[M/H]} (dex) & $1.95\pm0.27$ & $0.036\pm0.004$ & 426 \\
{[$\alpha$/M]} (dex) & $1.50\pm0.08$ & $0.012\pm0.002$ & 418 \\
\hline
\end{tabular}
\tablefoot{$s$ is given in the units of each parameter.}
\end{table}

\subsection{Distances and phase space coordinates}\label{subsec:distances}

We computed new spectro-photo-astrometric distances using the {\tt StarHorse} code \citep{Queiroz2018,Queiroz2023}. To do that, we used effective temperatures, surface gravities, and metallicities from FERRE, assuming minimal uncertainties of 50 K, 0.05 dex, and 0.05 dex, respectively, partly also accounting for systematic uncertainties in stellar models. Parallaxes as well as {\it Gaia}, Pan-STARRS1, 2MASS, and AllWISE magnitudes, and their respective uncertainties, were calibrated as in \citet{Anders2022}. This run resulted in 5,698 stars with WEAVE-derived distances\footnote{{\tt StarHorse} does not converge for stars with parameters $>4\sigma$ incompatible with the PARSEC 1.2S+COLIBRI\_S37 stellar evolution models \citep{Bressan2012, Marigo2017} used in the Bayesian inference (see e.g. \citealt{Anders2022})}.

\begin{figure}
\includegraphics[width=0.45\textwidth]{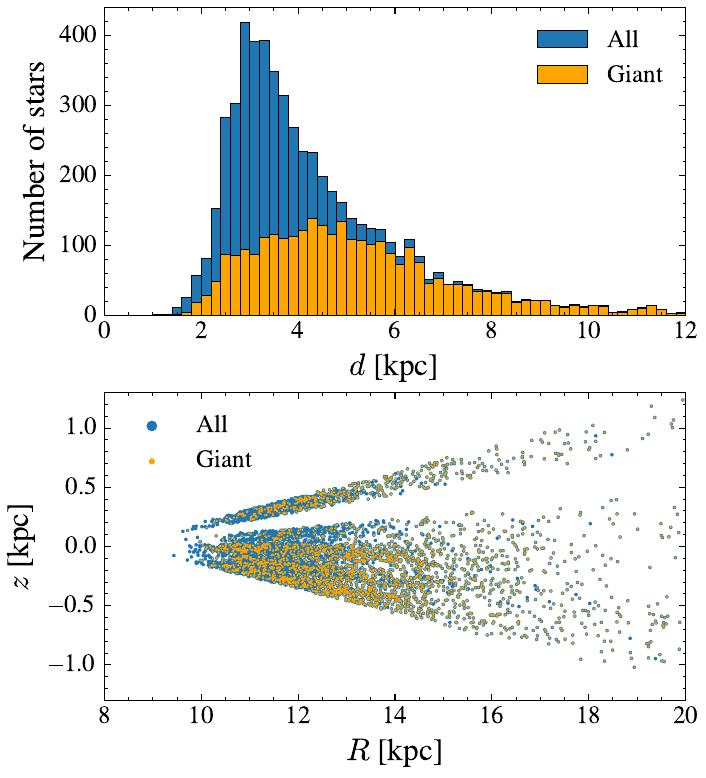}
 \caption{Top: Heliocentric distance histogram of the WEAVE sample. The blue and orange histograms represent all stars and giant stars ($\log g<3.5$ and $T_\mathrm{eff} < 5500$ K), respectively.
  Bottom: $R$--$z$ distribution of all stars (blue) and giant stars (orange).}
  \label{fig:dist_Rz}
\end{figure}

The WEAVE-based distance distribution for our targets is shown in \f\ref{fig:dist_Rz}. We can see that the distance distribution is broad, with values ranging from 2 to 12 kpc and peaking at $d\simeq3$ kpc, 
with a significant fraction of targets being located in the most distant parts of the outermost disc ($\sim 30\%$ of stars beyond $d=5$ kpc). 

To convert from heliocentric to Galactocentric cylindrical coordinates, we assumed $R_0 = 8.277\,\mathrm{kpc}$ \citep{Gravity2022} and $z_0 = 20.8\,\mathrm{pc}$ \citep{Bennett2019} as the distances of the Sun from the Galactic centre and mid-plane, respectively.
For the solar velocity, we adopted $(U_0, V_0+v_\mathrm{c}, W_0) = (9.3, 251.5, 8.59)\,\mathrm{km\,s^{-1}}$, derived from the proper motion \citep{Reid2020} and radial velocity \citep{Gravity2022} of Sgr~A*.

After converting to cylindrical phase space coordinates, we see that our sample reaches galactic radii of 18--20~kpc (bottom panel of \f\ref{fig:dist_Rz}). The typical distance error (taking half of the difference between the 16th and 84th percentiles of the posterior distribution in distance) for stars with $R>18$~kpc is $\lesssim15\%$. We note, however, that this does not include systematic errors and relies on the assumed spectroscopic uncertainties. Besides the present Galactocentric radius $R$, we used the guiding radius $R_\mathrm{g}$, computed as explained in Appendix~\ref{app:chemical_by_guiding_radius}.

\section{Quality assessments}\label{sec:quality}

\subsection{Example spectra}
\label{subsec:spectra}

\begin{figure*}
    \centering
    \includegraphics[width=0.85\textwidth]
        {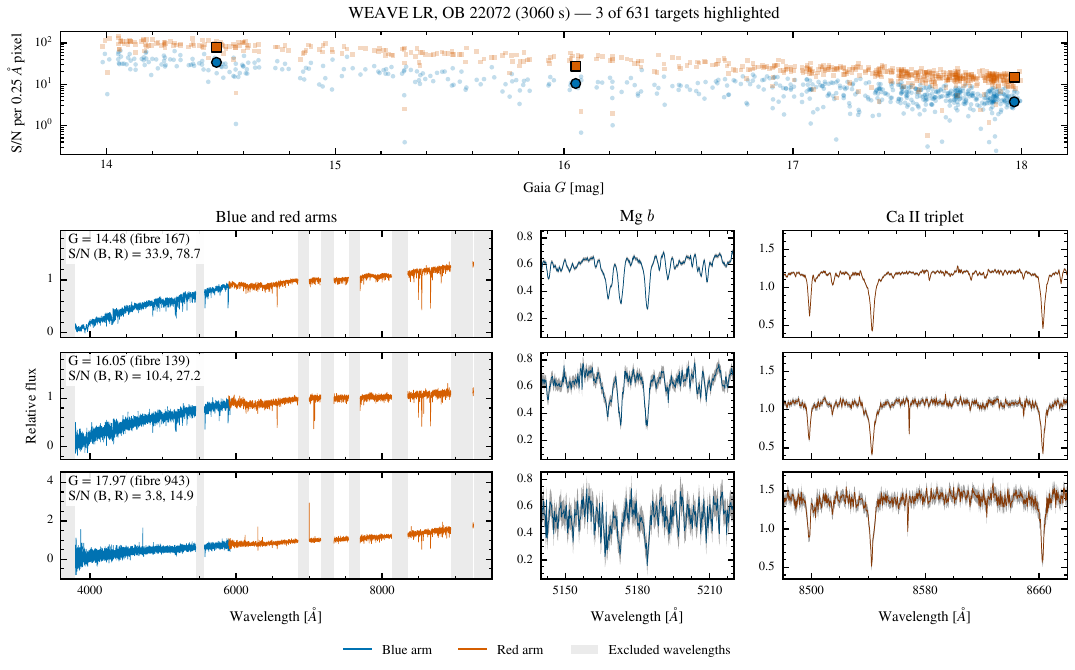}
    \caption{
    Example WEAVE GA-LRdisc spectra from OB~22072. The upper panel shows
    the median blue- and red-arm S/N per 0.25~\AA\ pixel against \emph{Gaia}
    $G$ for all 631 selected targets. Large outlined symbols mark the three
    stars shown below, ordered by increasing magnitude ($G=14.48$, 16.05,
    and 17.97). The left column shows both arms. The middle and right columns
    show the Mg~$b$ and \ion{Ca}{ii} triplet regions, respectively.
    For each star, we divide the flux density in both arms by the mean over
    its valid red-arm pixels at 7000--7100~\AA, giving unit mean relative
    flux in this interval. This scaling preserves the negative flux estimates
    in individual sky-subtracted pixels at the low-S/N blue end.
    Grey intervals mark wavelengths excluded by the APS and gaps between
    detectors (see Sect.~\ref{subsec:spectra}). Shading in the enlarged
    panels shows the formal L1 $1\sigma$ flux uncertainties divided by the
    same reference flux. 
}
    \label{fig:weave_example_spectra}
\end{figure*}

Figure~\ref{fig:weave_example_spectra} shows the WEAVE LR spectra of three stars observed in OB~22072 with a total exposure time of 3060~s. The upper panel highlights these stars among the 631 active science targets in this OB with positive RVSpecFit and FERRE S/N estimates. Of these targets, 79 satisfy our quality, temperature, gravity, and colour cuts.\footnote{We required a unique \emph{Gaia} counterpart, an RVSpecFit warning flag of zero, positive S/N in both arms, $4800\leq T_{\rm eff}\leq5500$~K, $2.6\leq\log g\leq3.8$, and $1.45\leq G_{\rm BP}-G_{\rm RP}\leq1.9$.}
We selected the examples by \emph{Gaia} $G$ alone, taking the two stars closest to 14.5 and 16.0 and the faintest star in this subset. Their measured magnitudes are $G=14.48$, 16.05, and 17.97, respectively. Table~\ref{tab:spectral_examples} lists their fitted stellar parameters.

For \f\ref{fig:weave_example_spectra}, we multiplied the L1 spectra by their supplied sensitivity functions, and retained the native 0.25~\AA\ sampling without smoothing or an additional wavelength shift. The reported S/N is the median over valid L1 pixels with positive inverse variance and sensitivity.
The displays and comparisons additionally require valid RVSpecFit fluxes and positive errors. The resulting exclusions marked with grey vertical bands include arm edges, the blue-arm gap, the red-arm gap, and several red intervals with telluric bands.
The faintest example has blue-arm S/N of 3.8 and red-arm S/N of 14.9 but its \ion{Ca}{ii} triplet remains identifiable despite the much noisier spectra.

\begin{table}[t]
\caption{Properties of the three stars shown in Fig.~\ref{fig:weave_example_spectra}. Radial velocities are from RVSpecFit. The tabulated $T_{\rm eff}$, $\log g$ (cgs), [M/H] (dex), and [$\alpha$/M] are native FERRE estimates.}
\label{tab:spectral_examples}
\centering
\small
\setlength{\tabcolsep}{3pt}
\begin{tabular}{rrrrrc}
\hline\hline
$G$ & RV (km\,s$^{-1}$) & $T_{\rm eff}$ (K) & $\log g$ & [M/H] & [$\alpha$/M] \\
\hline
14.48 & 23.03$\pm$0.83 & 5036$\pm$35 & 3.23$\pm$0.06 & $-0.20\pm 0.04$ & $0.03\pm 0.02$  \\
16.05 & 13.64$\pm$1.01 & 5141$\pm$99 & 3.25$\pm$0.14 & $-0.33\pm 0.07$ & $-0.02\pm 0.05$ \\
17.97 & 11.51$\pm$1.59 & 4991$\pm$246 & 3.30$\pm$0.36 & $-0.66\pm 0.16$ & $0.20\pm 0.11$  \\
\hline
\end{tabular}
\end{table}

\subsection{Quality of the target selection}\label{subsec:target}


  \begin{figure}
\includegraphics[width=0.45\textwidth]{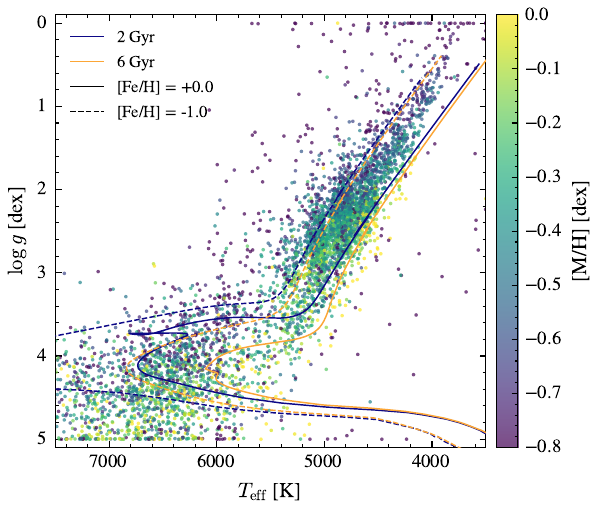}
       \caption{FERRE {\it Kiel} diagram colour-coded by [M/H]. BaSTI solar-scaled stellar isochrones for different ages and metallicities are overplotted for reference.}
          \label{fig:kieldiagram}
 \end{figure}

\begin{figure}
\includegraphics[width=0.45\textwidth]{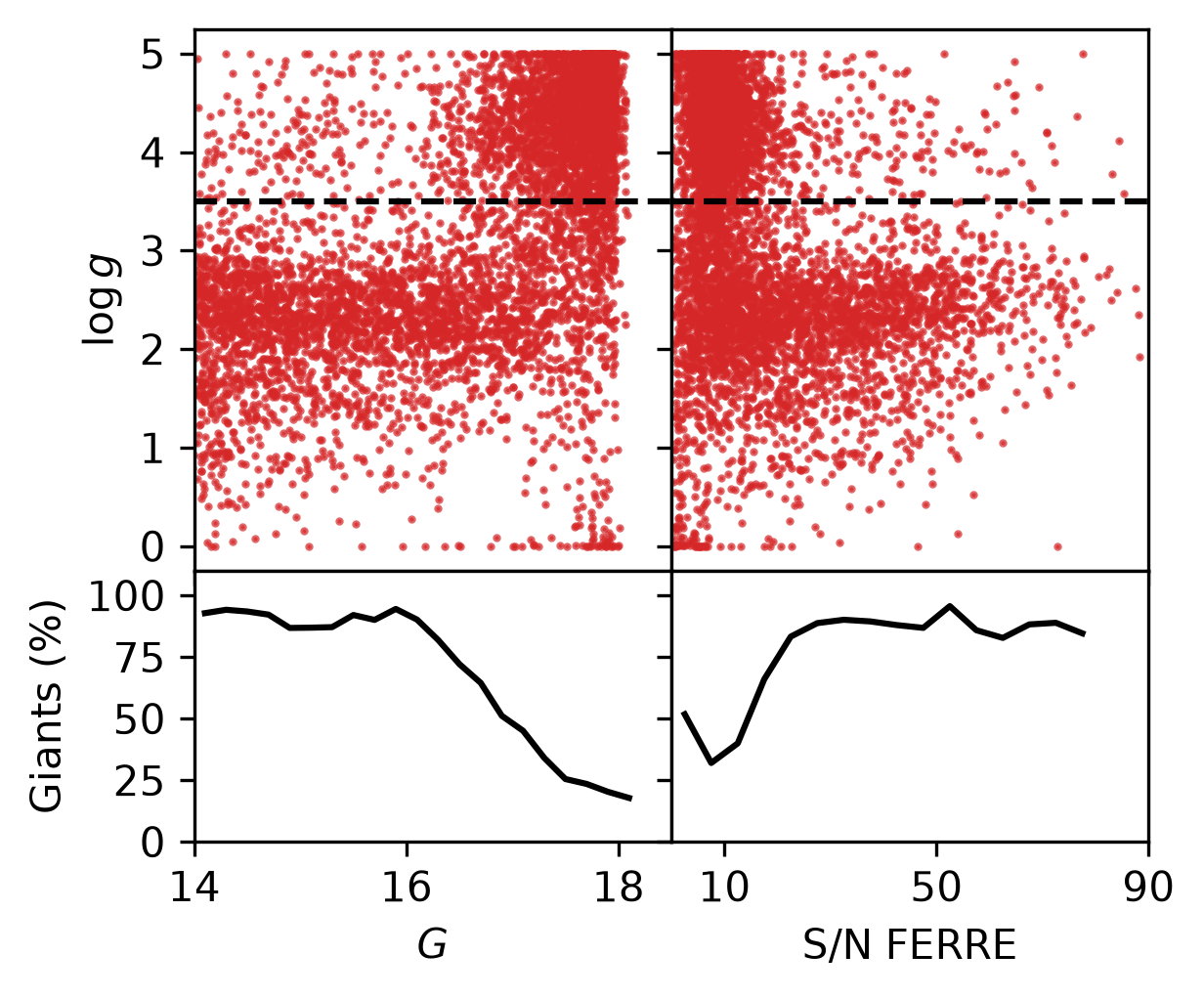}
       \caption{Performance of the selection function as a function of $G$ magnitude (left) and S/N (right). The top panels show the $\log g$ measured by FERRE. The horizontal line at $\log g=3.5$ represents our fiducial limit to separate dwarfs from giants. The bottom panels show the percentage of giants ($\log g < 3.5$) in bins of 0.2 mag in $G$ and 5 in S/N, for bins with at least 10 stars.}
          \label{fig:contamination}
 \end{figure}

Figure \ref{fig:kieldiagram} shows the derived FERRE {\it Kiel} diagram for all sources. We see that most of the stars fall in the red giant branch, with $\log g<3.5$ and $T_{\rm{eff}}<5500$ K, consistent with the goal of the GA-LRdisc selection function for the outer disc. However, we find a non-negligible number of them below the subgiant branch, which is poorly populated due to the fast evolution of the tracks there. Those stars are most likely main-sequence dwarfs that were misinterpreted as red giants due to large parallax uncertainties and lack of precision in the extinction maps used to select them. We also find in this figure that some stars lie on the edges of the FERRE grids, that is, at $\log g=0$ and $\log g=5$.

Figure~\ref{fig:contamination} shows the performance of the target selection as a function of $G$ magnitude (left column) and FERRE S/N (right column). The top
panels display the $\log g$ derived by FERRE for each observed target, with the horizontal dashed line at $\log g = 3.5$ indicating our fiducial limit to
separate dwarfs from giants. The bottom panels show, in bins of 0.2 mag in $G$ and 5 in S/N (we set a minimum number of 10 stars per bin), the percentage of targets classified as giants according to this criterion (black line). 
One can notice that the purity of giants selection drops below 50\% at $G>17$ or ${\mathrm S/N} < 15.$ Most of this is a target selection effect, although we cannot rule out a contribution from the larger parameter uncertainties of low-S/N spectra.

\subsection{Quality of stellar parameters and radial velocities} \label{subsec:products}

\ff\ref{fig:kieldiagram} provides further validation of the parameters obtained from the SV spectra. In this figure, we colour-coded the observed stars according to the [M/H] derived by FERRE, where we can see that at fixed surface gravity, the hotter the red giant, the more metal-poor it is, yielding a soft gradient in metallicity in the giant branch, as expected. Indeed, we also overplotted the 2 and 6 Gyr solar-scaled BaSTI isochrones for $\text{[M/H]}=0.0$ and $\text{[M/H]}=-1.0$ \citep{Hidalgo2018} in which we can observe the same trend. We also see in this figure two small overdensities at fixed $T_{\rm{eff}}$ values around 4700 K and 5000 K, likely due to the grid of synthetic templates, as similarly seen also in other datasets such as DESI (see Fig. 5 in \citealt{Koposov2024}). We refer the reader to Hajnik et al. (in prep.; WEAVE APS Team) for more details on the stellar parameter pipeline and its validation.

\begin{figure}
\includegraphics[width=0.49\textwidth]{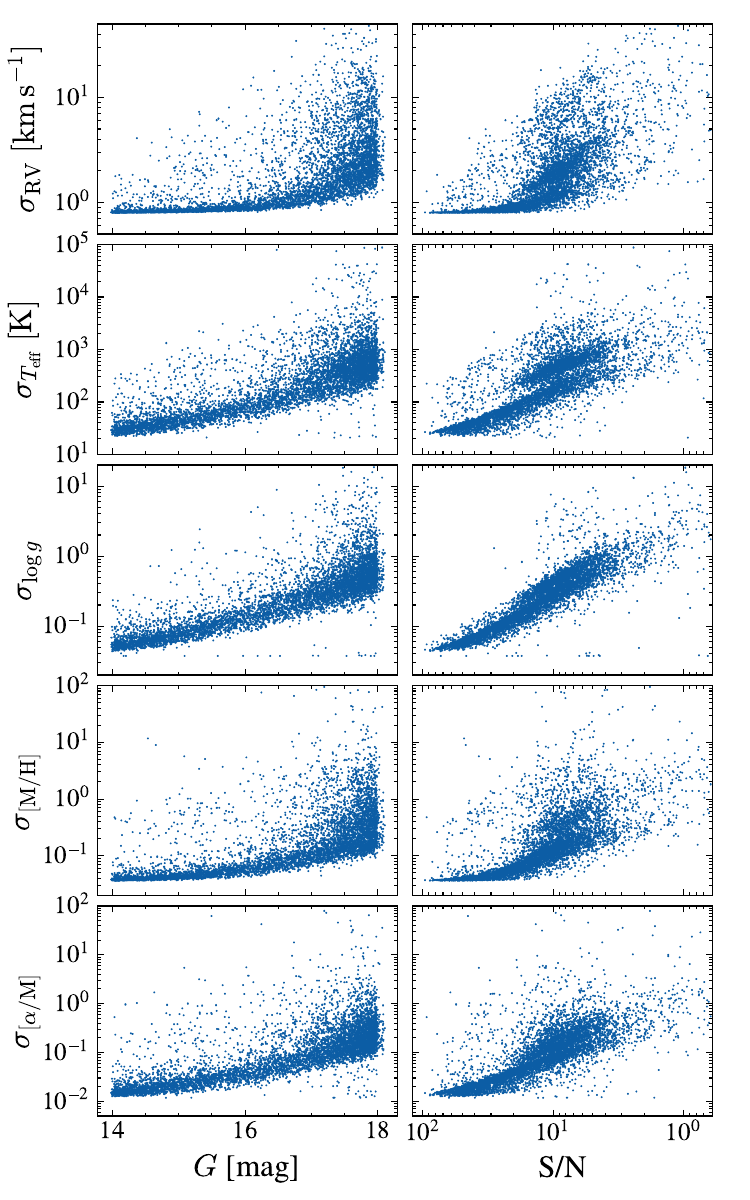}
\caption{Uncertainties in radial velocities and astrophysical parameters as functions of $G$ magnitude (left) and S/N (right). In the right-hand panels, the horizontal axis represents the RVSpecFit pipeline S/N for radial velocities and the FERRE pipeline S/N for the other parameters. We investigate the origin of the different overdensities in Appendix \ref{app:errorfit}.}
\label{fig:errors_weave_params}
\end{figure}     

We illustrate the derived parameter precisions for the 6075 SV targets in \f\ref{fig:errors_weave_params}. As expected, the radial velocity and stellar-parameter uncertainties degrade with increasing magnitude (decreasing S/N). The consistent relationship between S/N and magnitude demonstrates the predictable behaviour of the instrument and the consistency of its observational performance. For all parameters, the uncertainties exhibit a linear trend in logarithmic space as a function of both S/N and magnitude, which we fit in Appendix~\ref{app:errorfit}. The distribution of the observational uncertainties in the atmospheric parameters, metallicity, and [$\alpha$/M] reveals two or three distinct groups, particularly in their uncertainty distributions as a function of S/N, mostly related to dwarf and giant stars and their different spectral features, which is also explored in Appendix \ref{app:errorfit}.

  \begin{figure}
        \includegraphics[width=0.5\textwidth]{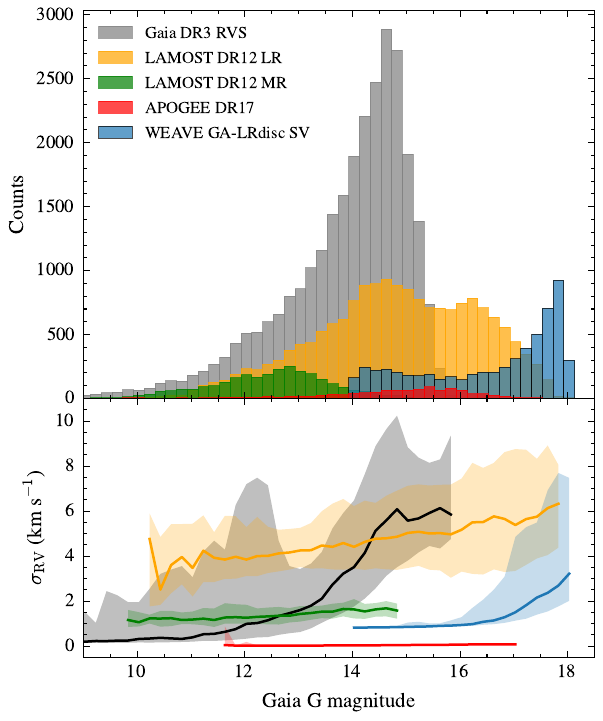}
       \caption{Top: Histogram of {\it Gaia} G magnitude for the targets with computed radial velocities in the SV fields for different surveys and datasets. Bottom: Median (solid line) and 16th and 84th percentiles (shades) of the radial velocity uncertainty for the different surveys.}
          \label{fig:gmag_vs_counts_rverr}
 \end{figure}

Finally, \f\ref{fig:gmag_vs_counts_rverr} shows how WEAVE radial velocities and their uncertainties fit within the general picture of Galactic spectroscopic surveys. The top panel shows the {\it Gaia} G magnitude distribution of stars in the GA-LRdisc SV fields observed by {\it Gaia} DR3 RVS (grey), LAMOST DR12 LR (orange), LAMOST DR12 MR (green), APOGEE DR17 (red), and WEAVE GA-LRdisc SV itself (blue). The bottom panel of the same figure shows the median radial velocity uncertainty for each of the surveys and its 16th and 84th percentiles as a function of G. 
Comparing both plots we see that the WEAVE GA-LRdisc sub-survey complements the other surveys by filling the range of magnitudes between 17 and 18, which most of the other datasets do not reach or reach only for few targets. 
The uncertainties in this region for WEAVE are of the order of 2-4 km s$^{-1}$, half of those in LAMOST. While {\it Gaia} DR3 RVS is by an order of magnitude more numerous than WEAVE, it only reaches $G=16$ at most, and with uncertainties above 5 km s$^{-1}$ (in the same magnitude range, the uncertainties for WEAVE are below 1 km s$^{-1}$). 
Appendix~\ref{app:SNR} (\f\ref{fig:rv_error_vs_snr}) complements this by showing the dependence of the radial velocity uncertainty with the S/N for each of the surveys.

\subsection{Validation with external data} 
\label{subsec:externalvalidation}


To validate the radial velocities and astrophysical parameters derived from the WEAVE data, we cross-matched our SV sample with \textit{Gaia} DR3 \citep{GaiaCollaboration2016, GaiaCollaboration2023}, APOGEE~DR17 \citep{Majewski2017, Abdurrouf2022}, and LAMOST DR12 LR \citep{Cui2012} catalogues. 
\textit{Gaia} RVS radial velocities are available for 1463 of our targets.
The APOGEE and LAMOST catalogues provide cross-match information with \textit{Gaia} (E)DR3. We therefore merged them with the WEAVE-\textit{Gaia} catalogue using the \textit{Gaia} source ID as the matching key.
A total of 118 stars are common in WEAVE and APOGEE, while 610 stars are common in WEAVE and LAMOST.

\begin{figure}
 \begin{center}
\includegraphics[width=0.49\textwidth]{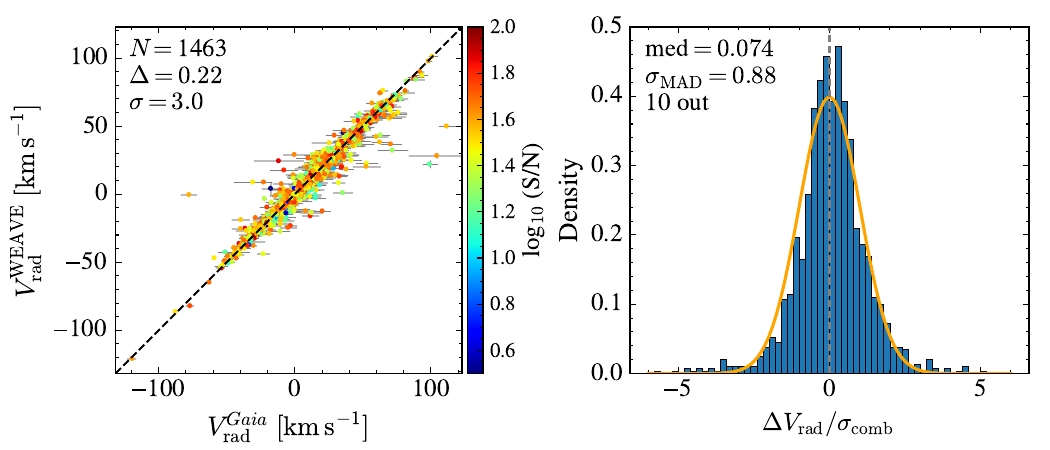}
\caption{Left: One-to-one comparison of radial velocities measured by WEAVE (vertical axis) and \textit{Gaia} (horizontal axis). Marker colours indicate the S/Ns of the RVSpecFit pipeline.
         The number of the stars in the comparison ($N$), median offset ($\Delta = V_\mathrm{rad}^\mathrm{WEAVE} - V_\mathrm{rad}^\mathrm{Gaia}$), and robust scatter ($\sigma  $) are also given.
         Right: Distribution of normalised differences.
         The orange curve shows a normal distribution with a mean of zero and a standard deviation of one.
         The median and robust scatter of the normalised differences, together with the number of stars outside the plotted range, are also given.
        }
\label{fig:weave_gaia_rvs_comparison}
 \end{center}
 \end{figure}

\begin{figure*}
 \begin{center}
        \includegraphics[width=0.95\textwidth]{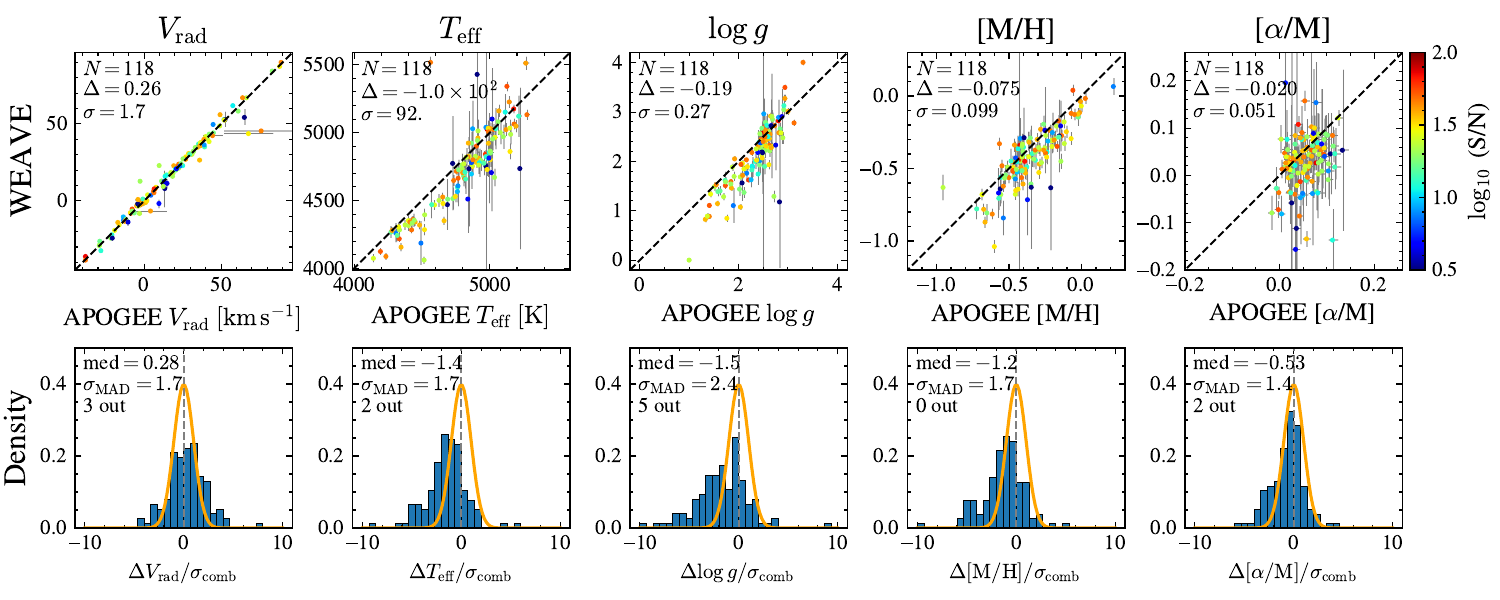}
				\caption{
				Same as \f\ref{fig:weave_gaia_rvs_comparison} but comparing WEAVE GA-LRdisc with APOGEE DR17 and including $V_{rad}$, $T_\mathrm{eff}$, $\log g$,  [M/H], and [$\alpha$/M], from left to right.
            }
          \label{fig:weave_apogee_comparison}
 \end{center}
 \end{figure*}

\begin{figure*}
 \begin{center}
\includegraphics[width=0.95\textwidth]{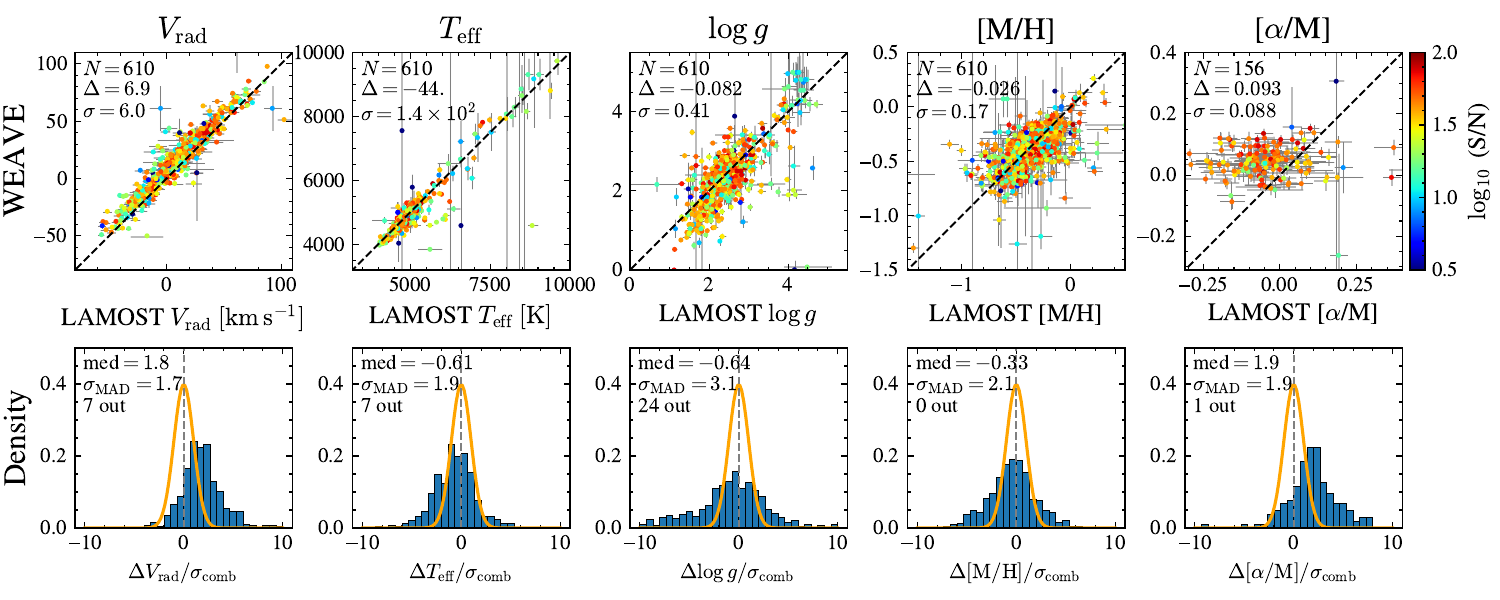}
\caption{Comparison with LAMOST DR12. The panels follow the same format as those in Fig.~\ref{fig:weave_apogee_comparison}.
}
\label{fig:weave_lamost_comparison}
\end{center}
\end{figure*}

The comparison plots for \textit{Gaia}, APOGEE, and LAMOST are shown in Figs.~\ref{fig:weave_gaia_rvs_comparison}, \ref{fig:weave_apogee_comparison}, and \ref{fig:weave_lamost_comparison}, respectively.
Each figure shows one-to-one comparisons of the parameters and the distributions of their normalised differences, defined as $(X^\mathrm{WEAVE}-X^\mathrm{external})/\sigma_\mathrm{comb}$, where $X$ is the parameter of interest and $\sigma_\mathrm{comb}$ is the combined uncertainty, defined by $\sigma_\mathrm{comb}^2 \equiv (\sigma_X^\mathrm{WEAVE})^2 + (\sigma_X^\mathrm{external})^2$ with $\sigma_X$ denoting the uncertainty in parameter $X$ for a given survey.  We also provide the median difference, together with their robust scatter, defined as 1.48 times the median absolute deviation (MAD) of the differences.

The radial velocities from WEAVE and \emph{Gaia} show good agreement in Fig. \ref{fig:weave_gaia_rvs_comparison}. In the left panel, the stars lie close to the one-to-one line, with a median offset of $0.22 \,\mathrm{km \,  s^{-1}}$ and a robust scatter of $3.0\,\mathrm{km \,s^{-1}}$.
The distribution of the normalised differences, shown in the right panel, is also consistent with a standard normal distribution.

Compared to APOGEE (Fig. \ref{fig:weave_apogee_comparison}), and to a lesser level to LAMOST (Fig. \ref{fig:weave_lamost_comparison}), the overall trend between the values obtained by WEAVE and these surveys is linear for all the parameters. In particular, the metallicity comparison between WEAVE and APOGEE yields a scatter of 0.099 dex, comparable to that reported for DESI \citep{Koposov2026}, which operates at a similar spectral resolution. We see a larger-than-expected scatter in the normalised residuals in the comparisons with both APOGEE and LAMOST. While APOGEE is known to report underestimated uncertainties \citep{Tsantaki2022}, the fact that the same behaviour appears in both comparisons suggests that the WEAVE uncertainties may still be slightly underestimated after the treatment explained in Sect. \ref{subsec:processing}.
We also observe significant offsets in some cases. Some are already known and quantified, and originate in the other surveys (e.g. an offset of about 5-7 km s$^{-1}$ in the LAMOST RVs; e.g. \citealt{Tsantaki2022, Feliciano-Souza2026, Liu2018}), while the origin of the others remains to be investigated (Hajnik et al. in prep.).

\section{Results with WEAVE SV GA-LRdisc data}\label{sec:results}

In this section, we highlight a few science results obtained with the WEAVE GA-LRdisc SV data. In particular, we analyse chemical-abundance trends as a function of position to the extremes of the outer disc (Sect. \ref{subsec:chemistry}), discuss the extent of kinematic ridges (Sect. \ref{subsec:kinematics}), and compare our observations to dynamical models of perturbed galaxy discs (Sect. \ref{subsec:modelcomparison}).



\subsection{Chemical trends}\label{subsec:chemistry}
\label{sec:chem}




In this subsection, we applied two further cuts to the final 6D phase-space catalogue described in \s\ref{subsec:distances} (5698 stars). Requiring S/N$_\mathrm{FERRE}>5$ and S/N$_\mathrm{RVSpecFit}>5$ leaves 4975 stars, and selecting giants ($\log g<3.5$ and $T_\mathrm{eff}<5500$\,K) leaves 2698 stars in all nine fields. The median calibrated uncertainties are 0.05\,dex in [M/H] and 0.03\,dex in [$\alpha$/M]. Restricting to giants provides a homogeneous tracer over the whole radial range.

\begin{figure}
  \centering
  \includegraphics[width=0.4\textwidth]{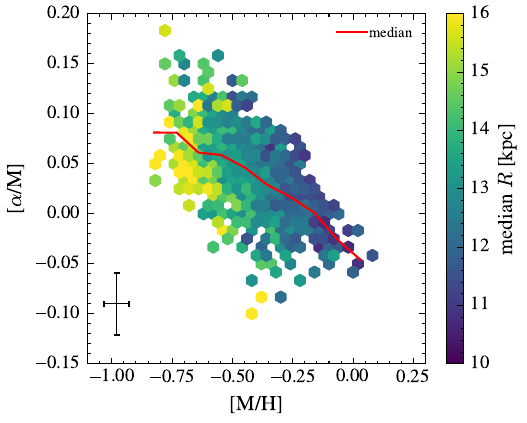}
  \caption{[M/H]--[$\alpha$/M] plane of the giant sample (2698 stars), colour-coded by the median Galactocentric radius $R$ per pixel (pixels with at least three stars). The red line shows the median [$\alpha$/M] in 0.1\,dex bins of [M/H] (bins with at least 30 stars). The cross shows the median uncertainties in [M/H] and [$\alpha$/M].}
  \label{fig:afe_all}
\end{figure}

\subsubsection{The [\texorpdfstring{$\alpha$}{alpha}/M]--[M/H] plane}
\label{sec:afe}

Figure~\ref{fig:afe_all} shows the [M/H]--[$\alpha$/M] plane of the SV sample, colouring the pixels by the median radius. As expected for the outermost disc {\citep[e.g.][]{Bensby2011, Anders2014}} where the thin disc dominates, the stars form a single, mostly low-$\alpha$ sequence along which [$\alpha$/M] decreases with increasing [M/H]. We note that the considerable scatter seen in the outer thin-disc sequence might be due to the errors in the parameters as the sequence is expected to be much thinner (e.g. \citealt{Hayden2015, Queiroz2020}).

The metal-poorest stars are found at the largest radii, consistent with inside-out growth of the disc from just outside the solar neighbourhood out to 16\,kpc \citep{Larson1976, Matteucci1989, Chiappini2001}, mirroring the larger radial extent of younger and lower-$\alpha$ populations found with APOGEE \citep{Bovy2016, Mackereth2017, Frankel2019}.

\subsubsection{Radial metallicity gradient}
\label{sec:radgrad}

\begin{figure}
  \centering
  \includegraphics[width=0.48\textwidth]{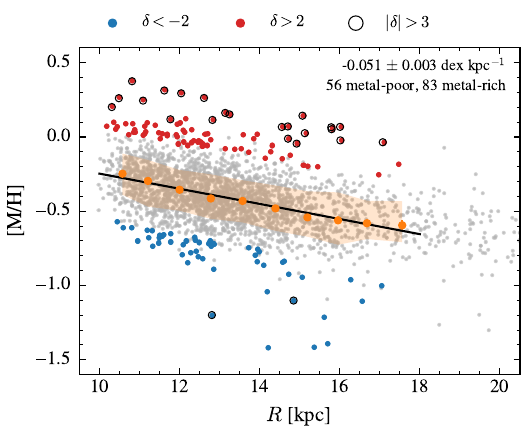}
  \caption{Radial metallicity profile against Galactocentric radius; the profile against guiding radius is shown in
    Fig.~\ref{fig:radial_Rg}. Grey points show individual stars; stars more than $2\sigma$ below (blue) and above (red) the gradient are coloured, and stars beyond $3\sigma$ are circled ($\delta$ defined in the text). Orange points and shading show the median [M/H] in radial bins, with bootstrap uncertainties and the 16th--84th percentiles, and the black line shows the linear fit to the medians, whose slope and the numbers of outliers are given in the top-right
    corner.}
  \label{fig:radial}
\end{figure}

Figure~\ref{fig:radial} shows the radial metallicity profile against $R$ (the profile against guiding radius $R_\mathrm{g}$ looks very similar and can be found in Appendix \ref{app:chemical_by_guiding_radius}). We fit the gradient over $10\le R\le18$\,kpc (2539 stars), where the radial bins are well populated; only 157 stars lie beyond 18\,kpc. Measuring the gradient using the median [M/H] in ten radial bins finds $\mathrm{d[M/H]}/\mathrm{d}R=-0.051\pm0.003$\,dex\,kpc$^{-1}$. The robust scatter of the residuals $\Delta\mathrm{[M/H]}$ (the [M/H] of each star minus the fitted gradient at its radius) is defined as 1.48 times their median absolute deviation, and measured as 0.15\,dex. Subtracting the median measurement uncertainty (0.05\,dex) in quadrature leaves an intrinsic scatter of $\sigma_\mathrm{int}\approx0.14$\,dex, the spread in [M/H] among stars at the same radius that is not due to measurement errors. It could reflect, for example, the range of stellar ages and radial migration. Comparing the radial metallicity gradient with the literature on radial abundance gradients in the Milky Way \citep[e.g.][]{Hayden2014, Anders2014, Magrini2023, Carbajo-Hijarrubia2024} is not trivial as other studies usually probe different radial ranges and are subject to different selection functions. Open clusters, for example, are on average younger than field giants. Over the same radial range as \citet{Magrini2023}, who measured $-0.044$\,dex\,kpc$^{-1}$ for open clusters at $R>11.2$\,kpc in the {\it Gaia}-ESO survey, we find $-0.042\pm0.003$\,dex\,kpc$^{-1}$, in excellent agreement. Our gradient is also close to that of the {\it Gaia} DR3 GSP-Spec sample near the plane ($-0.055\pm0.007$\,dex\,kpc$^{-1}$ at $R>7$\,kpc and $|z|\approx0.2$\,kpc), which becomes flatter with height \citep{GaiaCollaboration2023Chem}. Classical Cepheids, which trace the youngest stars, give gradients between $-0.041$ and $-0.071$\,dex\,kpc$^{-1}$ depending on the sample and radial range \citep{daSilva2023, Trentin2024}. Several studies report a flattening of the gradient in the outer disc, from $R\simeq12$\,kpc \citep[see the compilation in Table~4 of][]{Carbajo-Hijarrubia2024, daSilva2023}. Our profile also flattens, but further out: allowing a break in the fit to the binned medians gives slopes of $-0.061\pm0.003$ and $-0.021\pm0.006$\,dex\,kpc$^{-1}$ inside and outside $R\approx15.4$\,kpc, with a similar break against guiding radius, although only three of the ten radial bins lie beyond it.

We define outliers by the normalised residual $\delta=\Delta\mathrm{[M/H]}/\sqrt{\sigma_\mathrm{[M/H]}^2+\sigma_\mathrm{int}^2}$, flagging stars with $|\delta|>2$ and $|\delta|>3$ within the fitted range (Table~\ref{tab:outliers}). On the metal-poor side, the number of stars with $\delta<-2$ is consistent with that expected for a Gaussian (56, against 58 expected). The five stars with $\delta<-3$ have low S/N (median S/N$_\mathrm{FERRE}\approx7$) and large uncertainties (median 0.21\,dex). On the metal-rich side, there is a clear excess of 83 stars with $\delta>2$ and 22 with $\delta>3$, compared with 58 and 3.4 expected. The excess does not depend on the assumption of Gaussian residuals. A symmetric distribution with broader wings fitted to all residuals predicts 12 stars with $\delta>3$. We considered several explanations for the excess. The excess is strongest at low S/N, but persists among the third of the sample with the highest S/N (S/N$_\mathrm{FERRE}>32$; 4 stars with $\delta>3$ against 1.1 expected). Most are cool giants ($T_\mathrm{eff}<4700$\,K), as expected for metal-rich giants. They are spread evenly among the fields and radial bins, and have typical distance uncertainties and good \textit{Gaia} astrometry. They rotate 30\,km\,s$^{-1}$ more slowly than the rest of the sample, with guiding radii about 2\,kpc inside their present radii, i.e. they are seen near apocentre. Relative to the gradient in $R_\mathrm{g}$, the excess halves (12 stars with $\delta>3$ against 3.3 expected), so roughly half is due to blurring and the rest requires a change of guiding radius. They are therefore natural candidates for stars that have radially migrated from the metal-richer inner disc \citep[e.g.][]{Kordopatis2015,Kordopatis2025}. We cannot exclude a contribution from selection effects, and FERRE metallicities at super-solar values have not yet been fully validated.

\subsubsection{Vertical metallicity gradient}
\label{sec:vertgrad}
\begin{figure*}
  \centering
  \includegraphics[width=\textwidth]{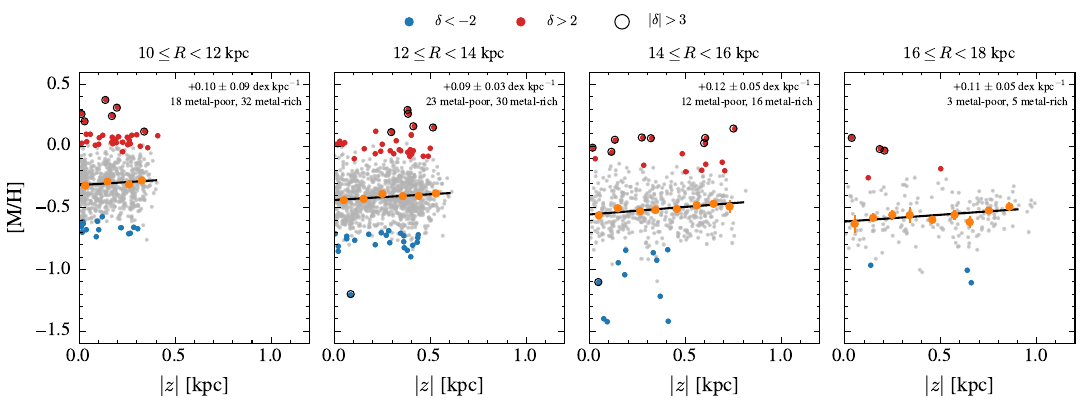}
  \caption{Vertical metallicity profiles in four radial slices. Colours and symbols for the outliers (defined relative
    to the radial gradient in $R$) are as in Fig.~\ref{fig:radial}. Orange points show the median [M/H] in 0.1\,kpc
    bins of $|z|$ with bootstrap uncertainties, and the black line shows the weighted linear fit to the medians, whose
    slope and the numbers of outliers are given in each panel.}
  \label{fig:vertical}
\end{figure*}

Figure~\ref{fig:vertical} shows the vertical metallicity profiles in four radial slices of the outermost disc. In no slice does [M/H] decrease with height. The binned medians vary by less than 0.14\,dex over the heights sampled, and the fitted slopes range from $+0.09\pm0.03$ to $+0.12\pm0.05$\,dex\,kpc$^{-1}$. At fixed $R$, $|z|$ is set mostly by the field, so these slopes are sensitive to metallicity offsets between fields, which span about 0.15\,dex. Fitting the trend within each field removes these offsets and gives $+0.02\pm0.03$\,dex\,kpc$^{-1}$, consistent with no vertical gradient. Below the plane, the trend is flat ($+0.01\pm0.02$\,dex\,kpc$^{-1}$). Above it, where only three fields are available, it is positive ($+0.18\pm0.03$\,dex\,kpc$^{-1}$). We cannot yet tell whether this reflects field offsets or a genuine north--south difference, for example due to the warp. The metal-poor and metal-rich outliers are spread over the range of heights sampled in each slice. 

This contrasts with the vertical gradients of about $-0.2$\,dex\,kpc$^{-1}$ found near the Sun \citep[e.g.][]{Cheng2012, Schlesinger2014}. \citet{Kordopatis2020} find $-0.24$ to $-0.17$\,dex\,kpc$^{-1}$ for $0<|z|<5$\,kpc, flattening from $R\approx6$ to $R\approx10$\,kpc, which they link to the thin-to-thick disc transition \citep{Cheng2012}. This transition contributes little at the heights probed here (88\% of our stars have $|z|<0.5$\,kpc). Combining all radii, we recover a similar value ($-0.16$\,dex\,kpc$^{-1}$), but only because more distant stars in our pencil beams are both further out and further from the plane. If confirmed, our result implies that the vertical gradient flattens faster with radius than previously thought (cf. \citealt{Hayden2014, Thomas2024}), as expected if the outer disc flares \citep[e.g.][]{Minchev2015}.

\begin{table}
  \caption{Metallicity outliers about the radial gradient in $R$, compared with a Gaussian residual distribution.}
  \label{tab:outliers}
  \centering
  \begin{tabular}{lrrr}
    \hline\hline
    Threshold & Expected & Metal-poor & Metal-rich \\
     & per tail & ($\delta<-k$) & ($\delta>k$) \\
    \hline
    $k=2$   & 57.8 & 56 & 83 \\
    $k=2.5$ & 15.8 & 13 & 36 \\
    $k=3$   &  3.4 & 5 & 22 \\
    $k=4$   &  0.1 &  3 &  3 \\
    \hline
  \end{tabular}
  \tablefoot{2539 giants in $10\le R\le18$\,kpc.}
\end{table}

\subsection{Kinematic substructure}\label{subsec:kinematics}

Local over-densities in velocity space within the solar neighbourhood, called {\it moving groups}, have been identified for decades \citep[e.g.,][]{Dehnen98,Skuljan99,Famaey2005,Antoja2008}. {\it Gaia} data allowed extending the characterisation of these moving groups to a large extension across the disc \citep{Antoja2018,Katz2018,Kawata2018}, notably revealing large ridges in the $R-V_\phi$ plane along the Galactic Centre-Sun direction, especially visible when coloured by the median $V_R$ as a function of position in this plane \citep{Ramos2018,Fragkoudi2019, Bernet2022, Bernet2024}. The origins of such moving groups can be diverse, but are most often attributed to resonances with the main non-axisymmetric components of the Galaxy, namely the bar and spiral arms \citep[e.g.,][]{Hunt2018, Khalil2025} and/or to perturbations from galactic satellites \citep[e.g.,][]{Laporte2019,Antoja2022}.



\begin{figure}
        \includegraphics[width=0.5\textwidth]{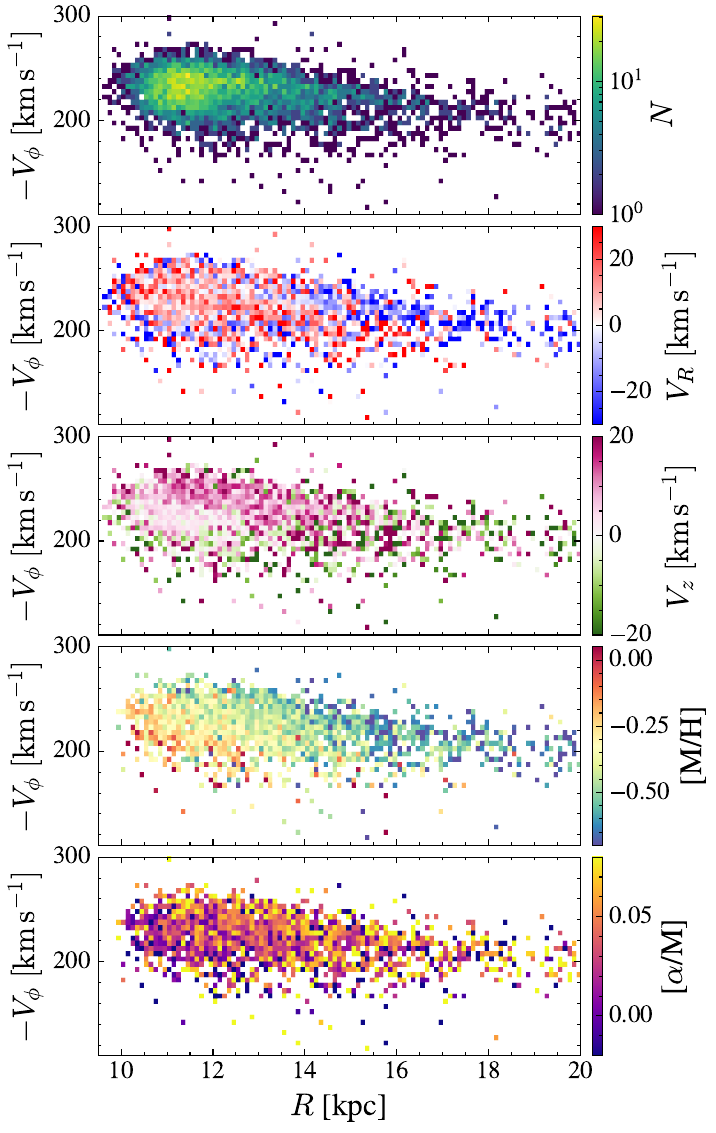}
       \caption{Kinematic and chemical trends in the $R$--$V_\phi$ maps. The first panel shows the number of stars in each $0.1\,\mathrm{kpc} \times 5\,\mathrm{km \, s^{-1}}$ bin. The second to fifth panels show median $V_R$, $V_z$, [M/H], and [$\alpha$/M], respectively, in each bin. In the second panel, our SV sample reveals an outer negative $V_R$ ridge (in blue) extending from $V_\phi \sim 240$ km s$^{-1}$ at $R\sim 13-14$ kpc to $V_\phi \sim 200$ km s$^{-1}$ at $R\sim 18$--20~kpc.}
          \label{fig:R_vphi}
 \end{figure}

Figure~\ref{fig:R_vphi} shows the kinematic and chemical trends of the sample in the $R$--$V_{\phi}$ plane, with $-V_{\phi}$ on the vertical axis and Galactocentric radius $R$ on the horizontal axis, covering $R \approx 10$--20~kpc. 
The top panel shows the number of stars in each bin and the second to fifth panels show the median $V_R$, $V_z$, $[\mathrm{M/H}]$, and $[\alpha/\mathrm{M}]$ in each bin, respectively.
Here, we applied a quality cut of S/N$_\mathrm{FERRE}>5$ and S/N$_\mathrm{RVSpecFit}>5$. For the maps of $[\mathrm{M/H}]$ and $[\alpha/\mathrm{M}]$, we only used giants ($\log g < 3.5$ and $T_\mathrm{eff} < 5500$\,K).

As expected, the smaller number of stars in our sample means that we barely resolve thinner substructures in the first panel compared to \textit{Gaia} data. However, our SV sample extends to $R \sim 18$--20~kpc, probing radii larger than those of all previous samples towards the anticentre direction. For example, with \textit{Gaia} DR3 data, the identification of such ridges with full 6D phase space data was limited to Galactocentric radii of $R \lesssim 12$~kpc, or reached $R>16$ kpc in   \cite{GaiaCollaboration2021Antoja} but without radial velocities, considering proper motions to build a $V_\phi$ proxy.


The first ~kpc of our sample is dominated by positive radial velocities (second panel of \f\ref{fig:R_vphi}). This can be associated to the anticentre ridge 1 \citep{GaiaCollaboration2021Antoja} with positive velocity \citep{Bernet2024} and is also consistent with the positive velocities seen at large angular momentum \citep{Antoja2022}. In the same range of distances we see predominantly positive vertical velocities (third panel) consistent with previous determinations  \citep[e.g.][]{Schoenrich2018,Cabrera-Gadea2024}.

The second panel ($V_R$) reveals an outer negative $V_R$ ridge (blue) in the $R-V_\phi$ plane, extending from $V_\phi \sim 240 \, {\rm km \, s}^{-1}$ at $R \sim 13-14$~kpc to  $V_\phi \sim 200 \, {\rm km \, s}^{-1}$ at $R \sim 18$--20~kpc. 
We note that distance errors will tend to elongate the velocity distribution in the direction that most ridges follow (Fig. 9 of \citealt{GaiaCollaboration2021Antoja}).
This, together with the distance errors at large distances, makes it complicated to establish the exact extension of the ridge. In fact, in the direction of the anticentre, it is $RV$ that mostly contributes to $V_R$. This means that the negative aspect of the ridge comes directly from WEAVE data, while its exact location in the $V_\phi-R$ plane is influenced by the distances and proper motions (as is $V_z$). The ridge is apparently metal-poor (fourth panel), but no clear vertical motion or $\alpha$ trend is associated with it.

This ridge can be associated with the AC newridge 2 seen in \citet{GaiaCollaboration2021Antoja}, which extends at least to $R\sim17$~kpc. While at that time, its $V_R$ could not be investigated since there were no available $RV$ for distant targets, its negative $V_R$ has been also seen by \citet{Bernet2024} with {\emph Gaia} DR3 reaching 14~kpc. More recently,  \citet{Feliciano-Souza2026} also detected it using a compilation of spectroscopic surveys without including WEAVE, which thus gives further validation to our dataset.  
In their case, the feature is traced up to $R\sim17$~kpc, while our data suggest it may reach up to 20~kpc, subject to uncertainties and biases in distance. An average negative radial velocity was observed in \citet{Cheng2020} using {\it Gaia} and APOGEE data and starting at 14~kpc, approximately coinciding with the start of our ridge.

We note that in the direction of the anticentre the disc midplane is not at $z=0$ kpc but at $z<0$ kpc due to the warp \citep[e.g.][]{Cabrera-Gadea2024}. This implies that, if the warp continues to larger radii, the observed pencil beam ($|b| < 6\deg$) would sample the bulk of the disc together with a preferential contribution from the upper wing of its vertical distribution, potentially biasing the dispersions upwards. 
In fact, the confirmation of a dominant negative radial motion in the outer part of the disc will directly impact the estimates for the precession rate of the warp and the rate of growth of its amplitude with time \citep[see Sect.~5.2 of][]{Cabrera-Gadea2024}, a factor usually overlooked because it only becomes significant at $R>$15~\kpc. Nonetheless, it contains useful information about the origin and time evolution of the outer disc corrugations.

This ridge, identified with our small SV sample, will clearly need to be investigated with further data from, e.g., {\it Gaia} DR4. However, it is already useful to discuss what the cause of this intriguing ridge might be. The outer disc of the Milky Way is known to be a heavily perturbed region, both vertically and radially (e.g. \citealt{Xu2015, GaiaCollaboration2021Antoja, Lambert2026}), which has been linked to its interaction with the Sagittarius (Sgr) dwarf galaxy (e.g. \citealt{Purcell2011, Laporte2018, Antoja2022, Asano2025, Bernet2025}). Therefore, in the next subsection we investigate the structure of the $R-V_\phi$ plane in different models. 

\subsection{Comparison with dynamical models}\label{subsec:modelcomparison}

We first investigate the kinematic substructure of an $N$-body simulation perturbed by such an impact with a dwarf galaxy, compared to an isolated case.

\citet{Asano2025} performed an $N$-body simulation of a perturbed disc galaxy based on the isolated $N$-body Milky Way model of \citet{Fujii2019}, which exhibits $R$--$V_\phi$ ridges generated by bar resonances \citep{Asano2020}.
They first constructed an axisymmetric initial model using the same parameter values as in \citet{Fujii2019} and evolved it in isolation for 8~Gyr.
They then introduced a Sgr dwarf-like satellite with a total mass of $5\times 10^{10} M_\odot$ and simulated the interaction for a further 3~Gyr.
During this period, the satellite passed through pericentre three times, losing mass by tidal stripping.

\begin{figure*}
\centering
        \includegraphics[width=0.9\textwidth]{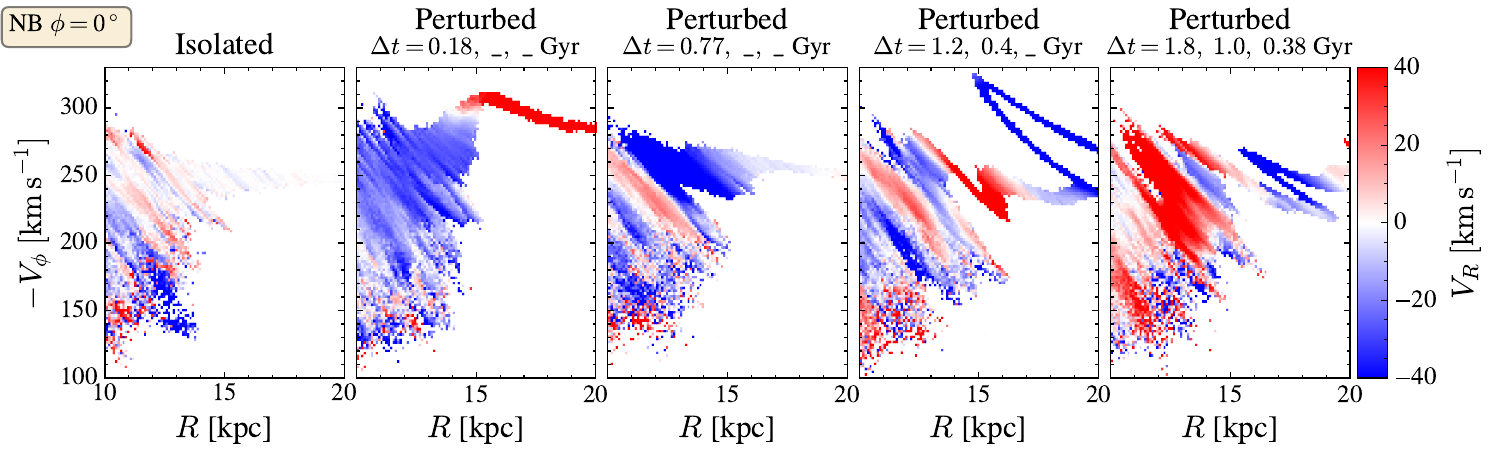}
        \includegraphics[width=0.9\textwidth]{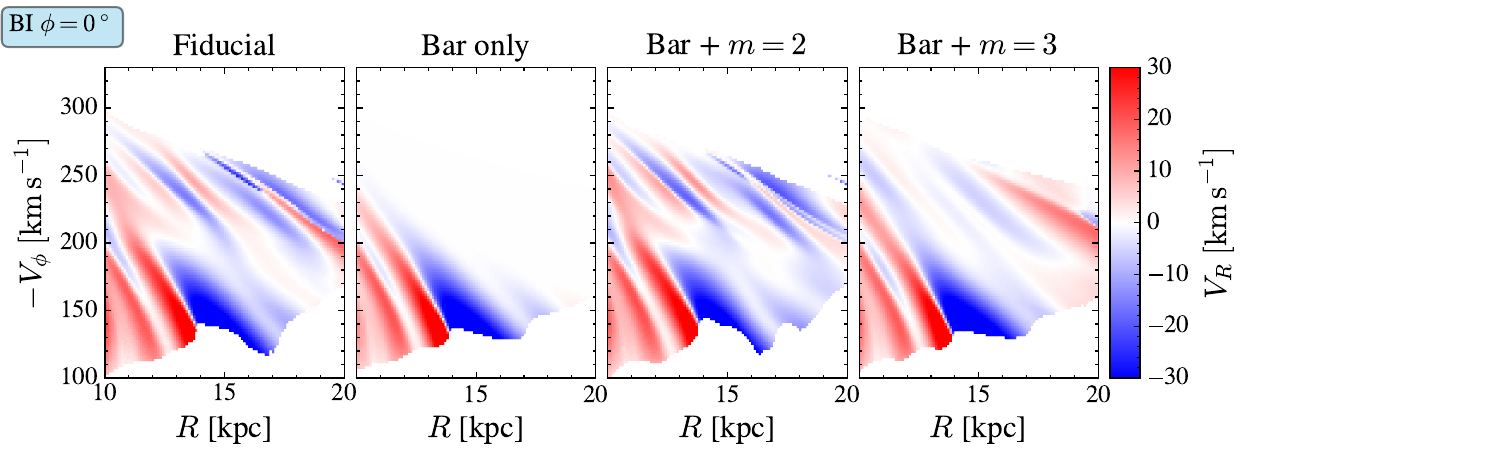}
       \caption{Ridges in the dynamical models.
       The top panels show the $R$--$V_\phi$ maps colour-coded by median $V_R$ in the $N$-body models of \citet{Asano2025}.
       The leftmost panel shows the map in the isolated model, while the others show the maps in the perturbed model. The second and third panels from the left correspond to times after the first encounter with the satellite but before the second. The fourth and fifth panels show the maps after the second and third encounters, respectively. The exact elapsed time since each pericentric passage of the satellite is given in the top of each panel.
       The bottom panels show $R$--$V_\phi$ maps computed with a backward integration in the \citet{Khalil2025} model. For each plot, pixels with density greater than $10^{-3}$ of the maximum value at each radius are shown.
       The first panel corresponds to the full \citet{Khalil2025} model. The second panel isolates the effect of the bar, whilst the third and fourth panels display the effect of the bar with only one spiral mode. This illustrates that the negative $V_R$ ridge is related to the $m=2$ spiral of the model.
       }
          \label{fig:Asano_Khalil_phi0}
 \end{figure*}

The top left panel of Fig.~\ref{fig:Asano_Khalil_phi0} shows the $R$--$V_\phi$ map of the isolated disc model, corresponding to the final snapshot of the simulation in isolation.
We show the distributions of particles within the azimuthal range of $-5^\circ < \phi < 5^\circ$, where $\phi=0$ is defined to be offset by $25^\circ$ from the bar's major axis and corresponds to the solar azimuth in the Milky Way.
The $R$--$V_\phi$ maps at other azimuths are shown in Appendix~\ref{app:ridges}.
The model hosts a bar and transient spiral arms, which generate many fine ridge structures in the $R$--$V_\phi$ plane at all three azimuthal positions.
The ridges become fainter with $R$, and the spread in $V_\phi$ also decreases with increasing radius, reflecting the radial decline in the velocity dispersion.

The second to fifth panels in the top row of Fig.~\ref{fig:Asano_Khalil_phi0} show the same $R$--$V_\phi$ maps after the satellite impacts.
In the perturbed model, $\phi=0$ is defined such that the satellite's orbit is consistent with the observed position of Sgr relative to the Sun (see Fig.~2 of \citealt{Asano2025}).
For comparison with the isolated model, we selected snapshots in which the bar orientation satisfies $20^\circ < \phi_\mathrm{bar} < 30^\circ$.
The second and third panels from the left show the maps following the first encounter with the satellite, while the fourth and fifth panels correspond to snapshots following the second and third encounters, respectively.
In general, impulsive encounters with satellites tidally induce spiral arms, which generate prominent $V_R$ ridges and oscillations in $V_\phi$ as a function of $R$ \citep{Antoja2022, Bernet2025}.
Features consistent with these expectations are visible in the maps of the perturbed model.
Shortly after the first encounter (second panel), the $V_\phi$ distribution exhibits oscillations with $R$, in contrast to the nearly flat distribution in the isolated model. 
The maps show a clear separation between broad regions dominated by particles with positive and negative $V_R$.
Interestingly, despite the strong impact of the satellite, the fine ridge structures associated with internal perturbations (i.e. the bar and spiral arms) remain visible and coexist with the tidal features.
At later times (third panel), the $V_R$ variations develop into narrower ridges as the arms wind up.
Following the subsequent encounters (fourth and fifth panels), the maps exhibit more complex patterns resulting from the combination of winding of tidal arms induced by previous encounters and the formation of new ones.

Comparing the $R$--$V_\phi$ maps of this $N$-body model with those of the SV sample, we find several similarities and differences.
First, the $N$-body models exhibit numerous fine ridge structures induced by internal bar and spiral perturbations, which are not visible in the SV data.
This is likely because the limited sample size of the SV data does not allow such fine structures to be resolved.
Second, in the isolated model, the ridges become fainter with increasing $R$, while this trend is not seen in either the perturbed model or the SV data.
Third, negative-$V_R$ ridges at larger $R$ appear in the perturbed model, consistent with the SV data, although there is not a perfect match between the shape of the simulated and observed ridge.
Based on these comparisons, the perturbed model seems to provide a better match to the SV data than the isolated model.

It is worth noting that \citet{Lambert2026}, who identified a similar outer negative $V_R$ ridge at higher Galactic latitudes in the Galactic anticentre using DESI data, also concluded that these features are consistent with the kinematic signatures of tidally induced spiral arms.
However, we cannot yet rule out an internal origin for the outer ridge.
As discussed next, models incorporating a bar and spiral structure tuned to reproduce stellar kinematics observed by \textit{Gaia} also show outer negative $V_R$ ridges.

Since the new outer ridge is most clearly identified in terms of its median Galactocentric radial velocity in Fig.~\ref{fig:R_vphi}, it is likely primarily associated with an in-plane non-axisymmetric perturbation of the disc, which does not mean that it is not coupled to a vertical one. The distinction between an internal and external perturbation can indeed be partly semantic if the internal perturbation has its root in an external one, which could for instance carve a groove in the disc \citep{derijcke2016}. In that respect, it is useful to examine what the recent (purely internal) in-plane modelling of the Galactic potential by \citet{Khalil2025}, adjusted to {\it Gaia} data only below $R = 12$~kpc, predicts for the outer disc. 

\citet{Khalil2025} did fit a parametric non-axisymmetric potential to the in-plane kinematics of about 17 million {\it Gaia} DR3 RVS disc stars, using backward integration \citep[see, e.g.,][]{Vauterin97,Bernet2024} of an action-based distribution function for the Galactic disc. The model contains a bar whose pattern speed was constrained by resonant features in local velocity space, and two spiral modes ($m=2$ and $m=3$) adjusted on top of the bar to the median $V_R$ map from {\it Gaia}. The model reproduces, without imposing it, the location of most spiral overdensities identified from young stars, most known ridges in the $R-V_\phi$ plane, as well as the map of median radial actions within the Galactic plane. The pattern speeds of the $m=2$ and 3 spiral modes were found to be 13.1 and 16.4 $\mathrm{km\,s^{-1}\,kpc^{-1}}$ respectively, thus putting their corotation radius quite far into the outer disc, i.e. at 17.6 and 14.4 kpc, potentially in association with a spiral mode excited by a perturbation of the outer disc \citep[e.g., a groove mode, see][]{derijcke2016}.  

Here, we ran a backward integration out to larger radii than in the original study, and obtained a prediction for outer ridges from this \citet{Khalil2025} model, without any adjustment. The results that can be compared to the SV sample data are displayed in the bottom row of Fig.~\ref{fig:Asano_Khalil_phi0}. A negative $V_R$ (blue) ridge is indeed predicted by the model in the first panel of the bottom row at roughly 14-18~kpc and at roughly the correct $V_\phi$. 
These predictions provide only a rough qualitative match to the observed SV data, and some of the other predicted ridges agree less well with the observations. Nevertheless, this ridge is predicted \textit{a priori} by the model, without any adjustment. This is notable because the model was adjusted to data at much smaller Galactocentric radii. The model also predicts a tight positive $V_R$ (red) ridge just above it, from 16~kpc to 20~kpc, and a second negative $V_R$ (blue) ridge at even larger $V_\phi$. The current SV sample does not provide enough stars to test these detailed predictions, which nevertheless provide interesting tests of the model for the future.

To identify the cause of the ridge in this model, we also ran backward integrations with only the bar, and with only one spiral mode associated with the bar. The bar potential of the model is basically zero in the outer Galaxy, meaning the bar-only model (second panel) does not produce any ridges at high $V_\phi$ in the outskirts, as expected given the properties of the Milky Way's bar as we understand it. However, in association with only the $m=2$ spiral (without the $m=3$ one, third panel) the negative $V_R$ ridge is produced. Therefore, it is clearly the $m=2$ spiral mode which is the cause of the observed outer negative $V_R$ ridge in the \citet{Khalil2025} model. Future data (Gaia DR4, WEAVE, and the combination of both) will allow us to confront its predictions in further detail. We therefore also display the predictions of the model at two different azimuths in Appendix~\ref{app:ridges} for such comparisons. 


    


    


\section{Conclusions}\label{sec:conclusions}

We presented the first data of the WEAVE GA-LRdisc sub-survey, obtained during SV in nine fields towards the Galactic anticentre ($179^\circ \le \ell \le 181^\circ$, $|b|\le 5^\circ$) and comprising 6\,075 targets with $14<G<18$. With a median S/N of $\sim 8 - 15$ in the wavelength ranges used by the RVSpecFit and FERRE pipelines, the spectra yield radial velocities with median uncertainties of $1 - 4$~km~s$^{-1}$. The uncertainties are below 1~km~s$^{-1}$ at $G\lesssim16$ and $2 - 4$~km~s$^{-1}$ at $17<G<18$. Although we calibrated these uncertainties using stars with repeated observations, our comparisons with APOGEE and LAMOST suggest that they might still be slightly underestimated. However, the magnitude range $17<G<18$ is reached neither by \textit{Gaia} RVS, LAMOST, nor APOGEE in this part of the sky, or only for very few targets. The combination of the medium resolution ($R \sim 5000$ targeted) with a wide ($366 - 959$~nm) wavelength coverage gives WEAVE a better S/N performance in terms of $\sigma_{RV}$ than LAMOST LR and MR and than the \textit{Gaia} RVS. Only APOGEE provides a better performance, but it only reaches magnitude $G\approx16-17$ and has much fewer targets than WEAVE GA-LRdisc. The comparison for the target stars that also have \textit{Gaia} DR3 RVS velocities displays a negligible zero-point offset, as well as residuals that are normally distributed, while atmospheric parameters agree well with APOGEE DR17 in $T_{\rm eff}$, $\log g$, $\rm{[M/H]}$ and [$\alpha$/M], with some offsets and dispersions that will need to be investigated. The agreement with LAMOST DR12 is comparable, once the anomalous $\sim 5-7$~km~s$^{-1}$ radial velocity offset of that survey is accounted for. Our target selection also works as expected: the sample is dominated by giant stars at heliocentric distances peaking at $3 - 4$~kpc with a tail extending beyond 10~kpc, i.e., covering Galactocentric radii from $R \sim 10$ to 18--20~kpc within a height $|z|\lesssim1$~kpc, and with a fraction of $\sim45\%$ of contaminant foreground dwarfs ($\log g > 3.5$) that can be readily identified from their spectroscopic $\log g$. Typical distance uncertainties in the outermost disc amount to $10-15\%$.

Combined with the astrometry of \textit{Gaia} DR3 and with spectro-photo-astrometric distance estimates, the SV sample provides 6D phase-space information well beyond the typically sampled Galactocentric radii within which kinematic substructures can be identified in the $R$-- $V_\phi$ plane with \textit{Gaia} alone. For this reason, despite its small size, our sample allows us to reveal a ridge (linked to the AC newridge 2  in \citealt{GaiaCollaboration2021Antoja}) of negative median $V_R$, running from $V_\phi \sim 240$~km~s$^{-1}$ at $R \sim 13 - 14$~kpc to $V_\phi \sim 200$~km~s$^{-1}$ at $R \sim 18$--$20$~kpc and possibly beyond, also recently identified by \citet{Feliciano-Souza2026}. The negative $V_R$ ridge is metal-poor ([M/H]$<-0.5$ dex), as expected for outer disc populations, and does not clearly display a coherent vertical motion or a clear [$\alpha$/M] trend.

An $N$-body simulation of a Milky Way-like disc perturbed by a Sgr-like satellite \citep{Asano2025} shows that such an impact does produce strong, azimuth-dependent $V_R$ features at large radii that qualitatively resemble the data. Moreover, a backward integration of the recent \citet{Khalil2025} Milky Way model, that was fitted to \textit{Gaia} DR3 RVS kinematics only at $R<12$~kpc, predicts, without any adjustment, such a negative-$V_R$ ridge at $R \sim 14$--18~kpc and at the observed $V_\phi$. Switching off the non-axisymmetric components of the \citet{Khalil2025} model one at a time shows that the ridge is generated by the slow $m=2$ spiral mode, whose corotation lies far out in the disc. The prediction is only qualitative, as other predicted ridges are not seen in the data, but still remarkable. Distinguishing internal from external origins for disc substructure is one of the central goals of Galactic archaeology, and it has proven difficult despite years of effort. Progress will require larger samples, wider azimuthal coverage, analysis of the correlations with vertical kinematics and complementary chemical information. WEAVE, which uniquely targets the outer disc, is well placed to provide them as the survey grows.

The GA-LRdisc SV data show a [M/H]--[$\alpha$/M] sequence that is predominantly low-$\alpha$. We find a radial metallicity gradient of $-0.051\pm0.003$\,dex\,kpc$^{-1}$ over $10\le R\le18$\,kpc, with a large intrinsic scatter ($\approx0.14$\,dex), and no significant vertical gradient up to $|z|\approx1$\,kpc. We find an excess of metal-rich stars at all radii (22 stars beyond $3\sigma$ against 3.4 expected), which are natural candidates for stars radially migrated from the inner disc.

The present SV sample represents less than 1\% of the planned GA-LRdisc sub-survey, yet it already illustrates how WEAVE can indeed bring new insights into the kinematics and dynamics of the outer Milky Way disc. The full survey will, for instance, map the median $V_R$, $V_z$ and chemistry in the $R$--$V_\phi$ plane over a wide range of Galactic azimuths, which will allow us to refine the models and simulations discussed above. \textit{Gaia} DR4 will extend RVS velocities to $G_{\rm RVS} = 16$ and improve the astrometry and astrophysical parameters, offering an independent exploration of this outer disc ridge, as well as a much larger overlap for the cross-calibration of WEAVE zero-points. 

WEAVE will still remain deeper than \textit{Gaia} DR4 and DR5 and provide the wide wavelength coverage needed for abundances. Nevertheless, the present study, together with the arrival of \textit{Gaia} DR4, will now be used to revise the GA-LRdisc observing strategy, towards a target sample that maximises the complementarity with future \textit{Gaia} releases. Together with other complementary ground-based surveys, this will then provide a near all-sky broadband spectroscopic view of the Galactic disc.

\clearpage

\begin{acknowledgements}
This work was (partially) supported by the Spanish MICIN/AEI/10.13039/501100011033 and by "ERDF A way of making Europe" by the European Union and by MICIU/AEI/10.13039/501100011033 and by the ``European Union Next Generation EU/PRTR’’, through grants  PID2024-157964OB-C21, PID2021-125451NA-I00, CNS2022-135232 and PID2024-160244NB-I00;
and the Institute of Cosmos Sciences University of Barcelona (ICCUB, Unidad de Excelencia Mar\'{\i}a de Maeztu) through grant CEX2024-001451-M and the project 2025-SGR-01646 GRC de l'Agència de Gestió d'Ajuts Universitaris i de Recerca (Generalitat de Catalunya).

Based on observations made with the William Herschel Telescope operated on the island of La Palma by the Isaac Newton Group of Telescopes in the Spanish Observatorio del Roque de los Muchachos of the Instituto de Astrofísica de Canarias.

Funding for the WEAVE facility has been provided by UKRI STFC, the University of Oxford, NOVA, NWO, Instituto de Astrofísica de Canarias (IAC), the Isaac Newton Group partners (STFC, NWO, and Spain, led by the IAC), INAF, CNRS-INSU, the Observatoire de Paris, Région Île-de-France, CONACYT through INAOE, the Ministry of Education, Science and Sports of the Republic of Lithuania, Konkoly Observatory (CSFK), Max-Planck-Institut für Astronomie (MPIA Heidelberg), Lund University, the Leibniz Institute for Astrophysics Potsdam (AIP), the Swedish Research Council, the European Commission, and the University of Pennsylvania.  The WEAVE Survey Consortium consists of the ING, its three partners, represented by UKRI STFC, NWO, and the IAC, NOVA, INAF, GEPI, INAOE, Vilnius University, FTMC – Center for Physical Sciences and Technology (Vilnius), and individual WEAVE Participants. Please see the relevant footnotes for the WEAVE website\footnote{\url{https://weave-project.atlassian.net/wiki/display/WEAVE}} and for the full list of granting agencies and grants supporting WEAVE\footnote{\url{https://weave-project.atlassian.net/wiki/display/WEAVE/WEAVE+Acknowledgements}}.

This work has made use of data from the European Space Agency (ESA) mission
{\it Gaia} (\url{https://www.cosmos.esa.int/gaia}), processed by the {\it Gaia}
Data Processing and Analysis Consortium (DPAC,
\url{https://www.cosmos.esa.int/web/gaia/dpac/consortium}). Funding for the DPAC
has been provided by national institutions, in particular the institutions
participating in the {\it Gaia} Multilateral Agreement.

Funding for the Sloan Digital Sky 
Survey IV has been provided by the 
Alfred P. Sloan Foundation, the U.S. 
Department of Energy Office of 
Science, and the Participating 
Institutions. 

SDSS-IV acknowledges support and 
resources from the Center for High 
Performance Computing  at the 
University of Utah. The SDSS 
website is www.sdss4.org.

SDSS-IV is managed by the 
Astrophysical Research Consortium 
for the Participating Institutions 
of the SDSS Collaboration including 
the Brazilian Participation Group, 
the Carnegie Institution for Science, 
Carnegie Mellon University, Center for 
Astrophysics | Harvard \& 
Smithsonian, the Chilean Participation 
Group, the French Participation Group, 
Instituto de Astrof\'isica de 
Canarias, The Johns Hopkins 
University, Kavli Institute for the 
Physics and Mathematics of the 
Universe (IPMU) / University of 
Tokyo, the Korean Participation Group, 
Lawrence Berkeley National Laboratory, 
Leibniz Institut f\"ur Astrophysik 
Potsdam (AIP),  Max-Planck-Institut 
f\"ur Astronomie (MPIA Heidelberg), 
Max-Planck-Institut f\"ur 
Astrophysik (MPA Garching), 
Max-Planck-Institut f\"ur 
Extraterrestrische Physik (MPE), 
National Astronomical Observatories of 
China, New Mexico State University, 
New York University, University of 
Notre Dame, Observat\'orio 
Nacional / MCTI, The Ohio State 
University, Pennsylvania State 
University, Shanghai 
Astronomical Observatory, United 
Kingdom Participation Group, 
Universidad Nacional Aut\'onoma 
de M\'exico, University of Arizona, 
University of Colorado Boulder, 
University of Oxford, University of 
Portsmouth, University of Utah, 
University of Virginia, University 
of Washington, University of 
Wisconsin, Vanderbilt University, 
and Yale University.

Guoshoujing Telescope (the Large Sky Area Multi-Object Fiber Spectroscopic Telescope LAMOST) is a National Major Scientific Project built by the Chinese Academy of Sciences. Funding for the project has been provided by the National Development and Reform Commission. LAMOST is operated and managed by the National Astronomical Observatories, Chinese Academy of Sciences.

KJD acknowledges support from the Science and Technology Facilities Council (STFC) through an Ernest Rutherford Fellowship (grant number ST/W003120/1). BA thanks the Spanish Ministry
of Science, Innovation and Universities and the State Research
Agency (MICIU/AEI) with the grant RYC2022-037011-I and by
the European Social Fund Plus (FSE+). 
BB, BF, AS and GM  acknowledge funding from the French Agence Nationale de la Recherche (ANR-25-CE31- 4684). YRK acknowledges funding from the European Research Council (ERC) under the European Union’s Horizon 2020 research and innovation programme (grant agreement No. 101117455).

TA acknowledges the support of the JSPS Overseas Research Fellowship. 
GFT acknowledges support from the Agencia Estatal de Investigaci\'on del Ministerio de Ciencia e Innovaci\'on (AEI-MCIN) under grant number PID2023-150319NB-C21 and the grant RYC2024-051016-I funded by MCIN/AEI/10.13039/501100011033 and by the European Social Fund Plus.

PD acknowledges the support of a UKRI Future Leaders Fellowship UKRI2762.

T.B. acknowledges financial support by grant No. 2024-04990 from the Swedish Research Council.

S.F. was supported by a project grant from the Knut and Alice Wallenberg Foundation (KAW 2020.0061 Galactic Time Machine). 
 
S.F. and T.B. acknowledge the funding support from the Royal Physiographic Society in Lund. 

\end{acknowledgements}

%

\bibliography{references}

\begin{appendix}

\section{Uncertainties in the SV GA-LRdisc data}\label{app:errorfit}

   \begin{figure*}
   \centering
        \includegraphics[width=0.7\textwidth]{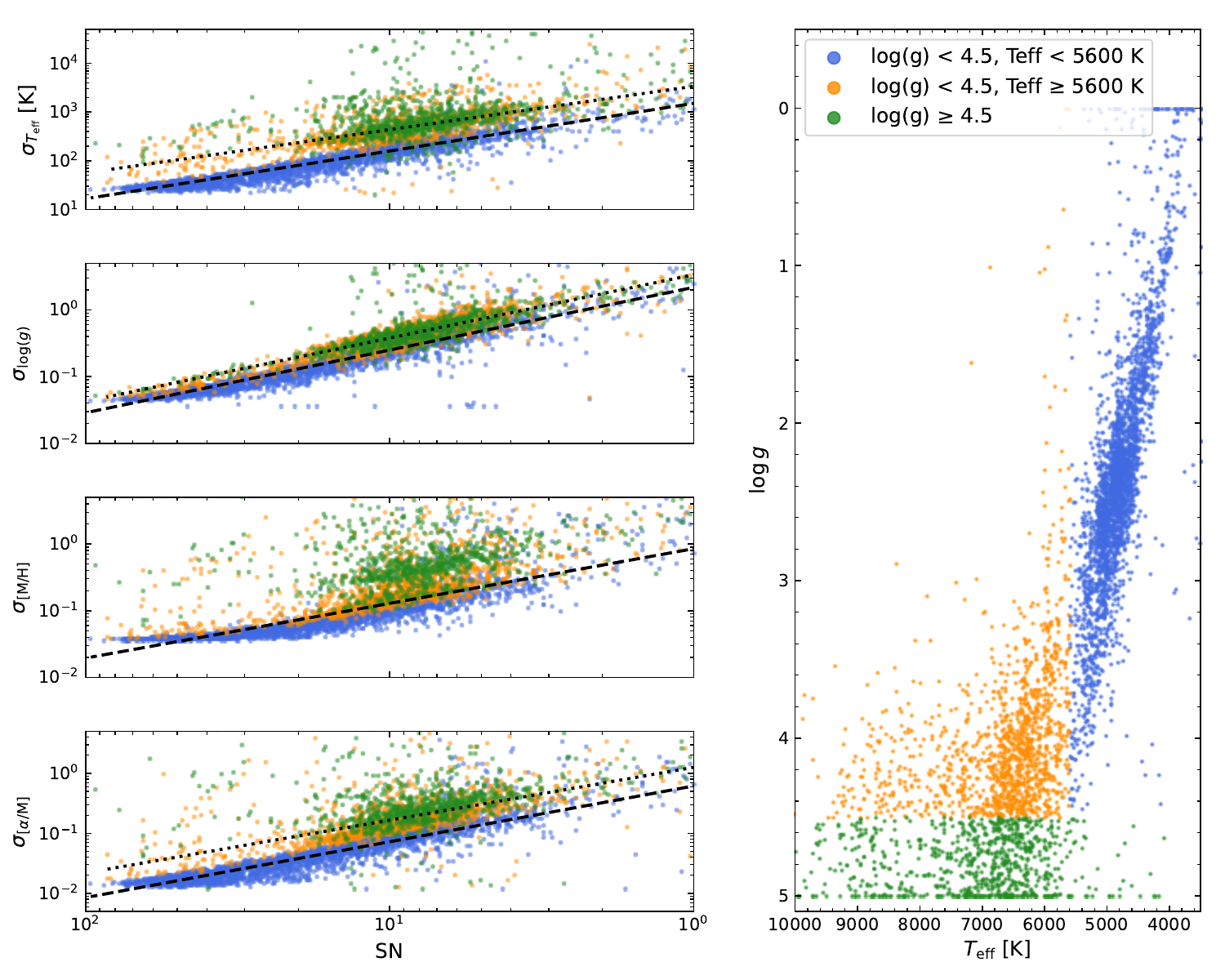}
       \caption{Uncertainties in astrophysical parameters as functions of S/N (left) and coloured for different groups in the Kiel diagram (right). }
          \label{fig:rv_error_vs_snr_colours}
 \end{figure*}
 
The uncertainties in \f\ref{fig:errors_weave_params} exhibit multiple trends. This is better illustrated in \f\ref{fig:rv_error_vs_snr_colours}. For effective temperature, surface gravity, and [$\alpha$/M], the observed separation is primarily driven by stellar effective temperature (separating dwarf and giant stars). Stars with $\mathrm{T}_{\mathrm{eff}} < 5600\,\mathrm{K}$ exhibit smaller uncertainties than hotter stars.
In contrast, the separation observed for metallicity is further driven by surface gravity. This in part also separates dwarfs and giants but in addition, at a given S/N, stars with $\log(g) > 4.5$ exhibit metallicity uncertainties 
larger than those of stars with lower surface gravity.

The trends seen in the uncertainties of the above groups are mostly linear in logarithmic space as a function of both S/N and magnitude and, thus, can be expressed as:
\begin{equation}
    \log_{10}(\sigma)= a \log_{10}(\mathrm{S/N})+b,
    \label{eq:uncert}
\end{equation}
where $a$ and $b$ are reported in Table~\ref{tab:parameter_uncertainties} for each parameter.

\begin{table}
    \centering
    \begin{tabular}{l|cc|cc}
        \hline
        & \multicolumn{2}{c|}{$T_{\mathrm{eff}} < 5600\,\mathrm{K}$}
        & \multicolumn{2}{c}{$T_{\mathrm{eff}} > 5600\,\mathrm{K}$} \\
        \cline{2-5}
        Parameter & $a$ & $b$ & $a$ & $b$ \\
        \hline
        $T_{\mathrm{eff}}$       & $-0.98$ & $3.18$  & $-0.89$ & $3.53$ \\
        $\log(g)$                 & $-0.94$ & $0.34$  & $-0.95$ & $0.53$ \\
        $[\alpha/\mathrm{M}]$   & $-0.93$ & $-0.21$ & $-0.88$ & $0.10$ \\
        \hline
        $[\mathrm{M/H}]^{\dagger}$ & $-0.82$ & $-0.07$ & \multicolumn{2}{c}{--} \\
        \hline
    \end{tabular}
    \caption{Parameters used in Eq.~\ref{eq:uncert} to compute the typical uncertainties in $T_{\mathrm{eff}}$, $\log g$, [M/H], and [$\alpha$/M] as a function of the S/N. Values are given separately for stars with $T_{\mathrm{eff}} < 5600\,\mathrm{K}$ and $T_{\mathrm{eff}} > 5600\,\mathrm{K}$. $^{\dagger}$For [M/H], a single set of values is reported, valid for stars with $\log g < 4.5$ regardless of $T_{\mathrm{eff}}$.}
    \label{tab:parameter_uncertainties}
\end{table}
\section{Comparison with different surveys}\label{app:SNR}

   \begin{figure}
        \includegraphics[width=0.45\textwidth]{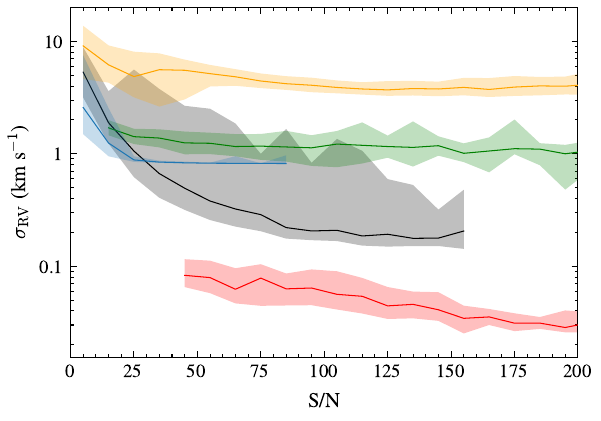}
       \caption{Median (solid line) and 16th and 84th percentiles (shades) of the radial velocity uncertainties as a function of S/N for the different surveys considered in Fig. \ref{fig:gmag_vs_counts_rverr}: \emph{Gaia} DR3 RVS (black), LAMOST DR12 LR (orange), LAMOST DR12 MR (green), APOGEE DR17 (red), and WEAVE GA-LRdisc SV (blue).}
          \label{fig:rv_error_vs_snr}
 \end{figure}

\ff\ref{fig:rv_error_vs_snr} shows the dependence of the radial velocity uncertainty with the S/N for some of the existing Galactic spectroscopic surveys. 
Only APOGEE DR17 gives a better $S/N-\sigma_{RV}$ performance than WEAVE, which is expected given that APOGEE has a resolution of 22,500, four times larger than the nominal $R=5,000$ of WEAVE MOS LR. However, APOGEE only reaches magnitude $G=17$ and has low statistics. Regarding the other surveys, they either have a lower resolution ($R_{LAMOST LR} = 1,800$) or a much narrower wavelength range to determine radial velocities than WEAVE. For instance, while $R_{Gaia RVS} = 11,500$, it is only focused in the \ion{Ca}{ii} triplet region, from 845 to 872 nm. A similar situation happens with LAMOST MR, with a resolution of 7,500 but with a blue arm covering 495–535 nm and a red arm covering 630–680
nm. Fig.~\ref{fig:rv_error_vs_snr} shows that the combination of a resolving power
of $R \sim 3,500-5,500$ and a wide wavelength coverage (366--959~nm) gives WEAVE MOS LR a
good compromise, with a better $\mathrm{S/N}$--$\sigma_{\mathrm{RV}}$ compared to other surveys.

\section{Chemical trends by guiding radius}
\label{app:chemical_by_guiding_radius}
\begin{figure}
  \centering
  \includegraphics[width=0.48\textwidth]{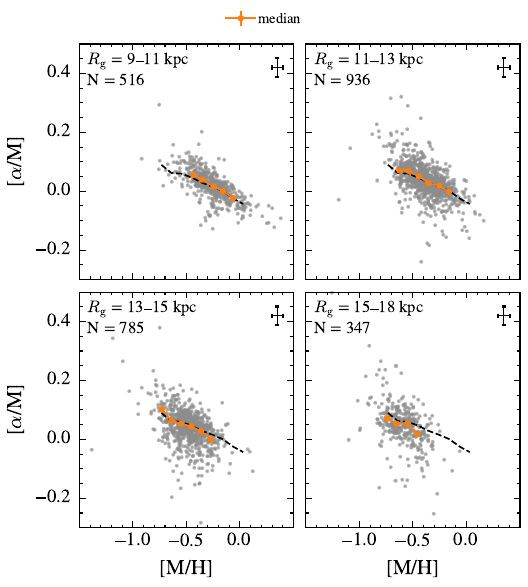}
  \caption{[M/H]--[$\alpha$/M] plane of the giant sample in four bins of guiding radius, with the number of stars given in each panel. Orange points show the median [$\alpha$/M] in 0.1\,dex bins of [M/H] with bootstrap uncertainties (bins with at least 30 stars). The dashed line shows the track of all stars with $9\le R_\mathrm{g}<18$\,kpc and is the same in every panel. The cross shows the median uncertainties in [M/H] and [$\alpha$/M].}
  \label{fig:afe_rg}
\end{figure}

To compute the guiding radius $R_\mathrm{g}$, defined by $R_\mathrm{g}\,v_\mathrm{c}(R_\mathrm{g})=L_z$, where $L_z$ is the vertical component of the angular momentum of each star, we use the rotation curve of \cite{Eilers2019}, which is linear over 5--25\,kpc, $v_\mathrm{c}(R)=v_\mathrm{c}(R_0)+(\mathrm{d}v_\mathrm{c}/\mathrm{d}R)\,(R-R_0)$ with
$\mathrm{d}v_\mathrm{c}/\mathrm{d}R=-1.7$\,km\,s$^{-1}$\,kpc$^{-1}$, normalised to $v_\mathrm{c}(R_0)=239$\,km\,s$^{-1}$. This normalisation follows from $V_0+v_\mathrm{c}=251.5$\,km\,s$^{-1}$
(\s\ref{subsec:distances}) with $V_0=12.24$\,km\,s$^{-1}$ \citep{Schonrich2010}. The relation is then a quadratic in $R_\mathrm{g}$, which we solve exactly. Guiding radii are defined only for prograde orbits
($L_z>0$), removing a further nine stars, all at $R\gtrsim 20$\,kpc.

An enhancement in [$\alpha$/M] can signal a period of enhanced star formation (e.g. the thick disc or pericentric passages of Sagittarius{; e.g. \citealt{Casamiquela2017, Laporte2018, RuizLara2020}}), so we examine this in more detail by dividing the sample into four bins of guiding radius (Fig.~\ref{fig:afe_rg}): 9--11, 11--13, 13--15 and 15--18\,kpc. We use the narrowest width that keeps at least 300 stars in each. In each bin, we compare the median [$\alpha$/M] in 0.1\,dex bins of [M/H] with the median track of all stars in the four bins together (dashed line), which is the same in every panel. 

In the three inner bins ($9\le R_\mathrm{g}<15$\,kpc), the median [$\alpha$/M] agrees with that of all stars to within 0.02\,dex (less than $3\sigma$) at all metallicities. Only the outermost bin ($15\le R_\mathrm{g}<18$\,kpc) differs: its sequence lies 0.01--0.03\,dex below that of all stars over $-0.8<$ [M/H] $<-0.5$ (up to $8\sigma$). For example, at $-0.8<$ [M/H] $<-0.5$ the median [$\alpha$/M] is 0.076\,dex at $R_\mathrm{g}<13$\,kpc and 0.057\,dex at 15--18\,kpc. A decline of the high-$\alpha$ population towards the outer disc has been reported in previous studies \citep{Bensby2011, Cheng2012b, Anders2014}. 

\begin{figure}
  \centering
  \includegraphics[width=0.48\textwidth]{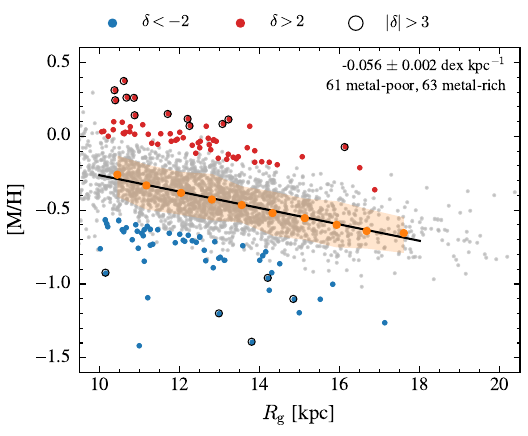}
  \caption{As Fig.~\ref{fig:radial}, but against guiding radius $R_\mathrm{g}$. The gradient, outliers and their
    numbers are measured about the fit in $R_\mathrm{g}$, so they differ slightly from those quoted in
    Sect.~\ref{sec:radgrad}, which refer to the fit in $R$.}
  \label{fig:radial_Rg}
\end{figure}

Figure~\ref{fig:radial_Rg} shows the radial metallicity profile against $R_\mathrm{g}$. The gradient is slightly steeper than against $R$ ($-0.056\pm0.002$ against $-0.051\pm0.003$\,dex\,kpc$^{-1}$), and the excess of metal-rich outliers is roughly halved (12 stars with $\delta>3$ against 3.3 expected).

\section{Azimuthal variation of the ridges in the dynamical models}\label{app:ridges}
\begin{figure*}
\centering
\includegraphics[width=0.9\textwidth]{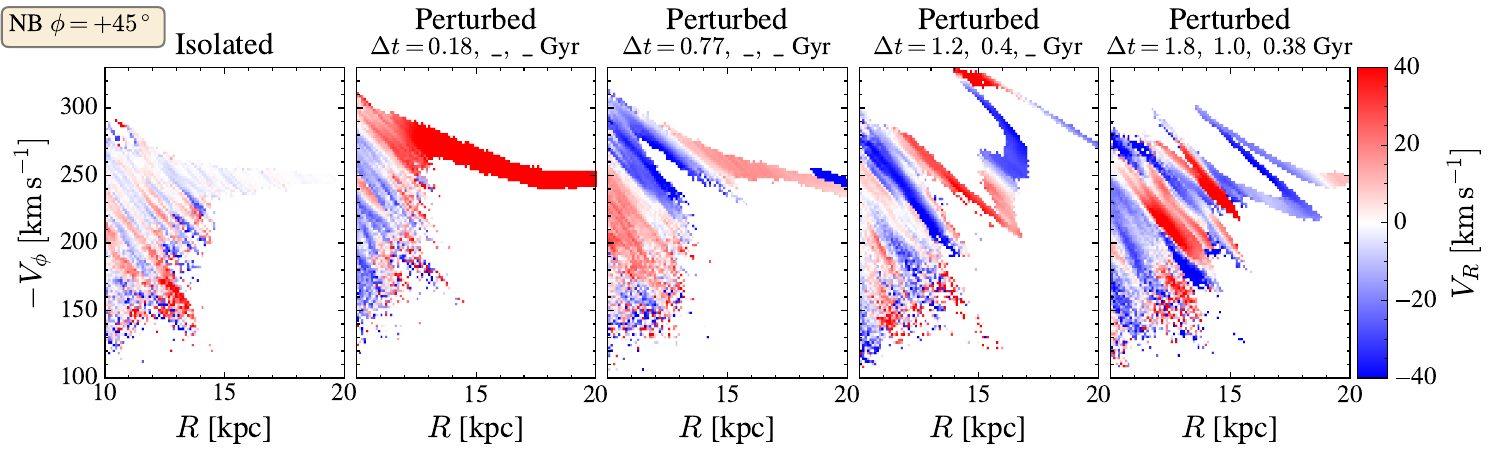}
\includegraphics[width=0.9\textwidth]{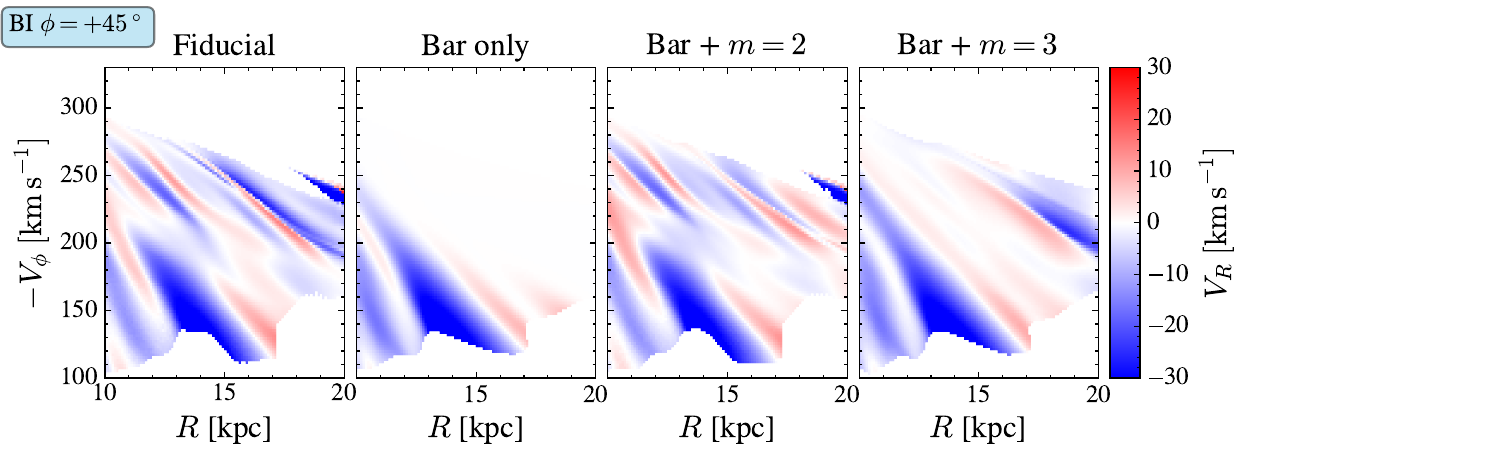}
\caption{Same as Fig.~\ref{fig:Asano_Khalil_phi0} but at the azimuth shifted by $+45^\circ$ in the direction of the galaxy rotation.}
\label{fig:ridges_p45}
\end{figure*}

\begin{figure*}
\centering
\includegraphics[width=0.9\textwidth]{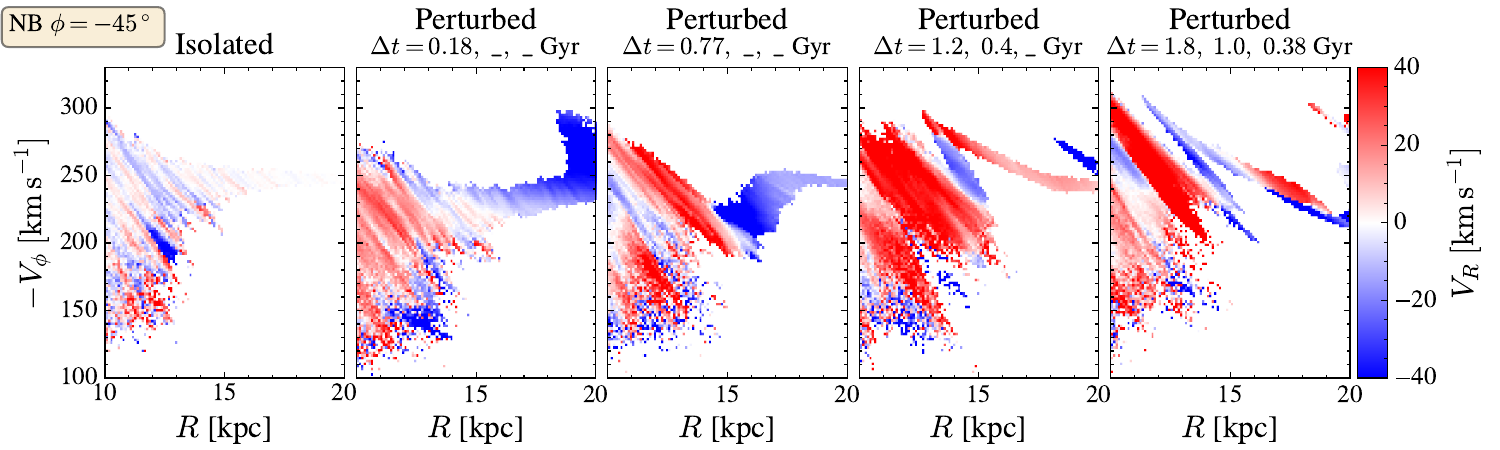}
\includegraphics[width=0.9\textwidth]{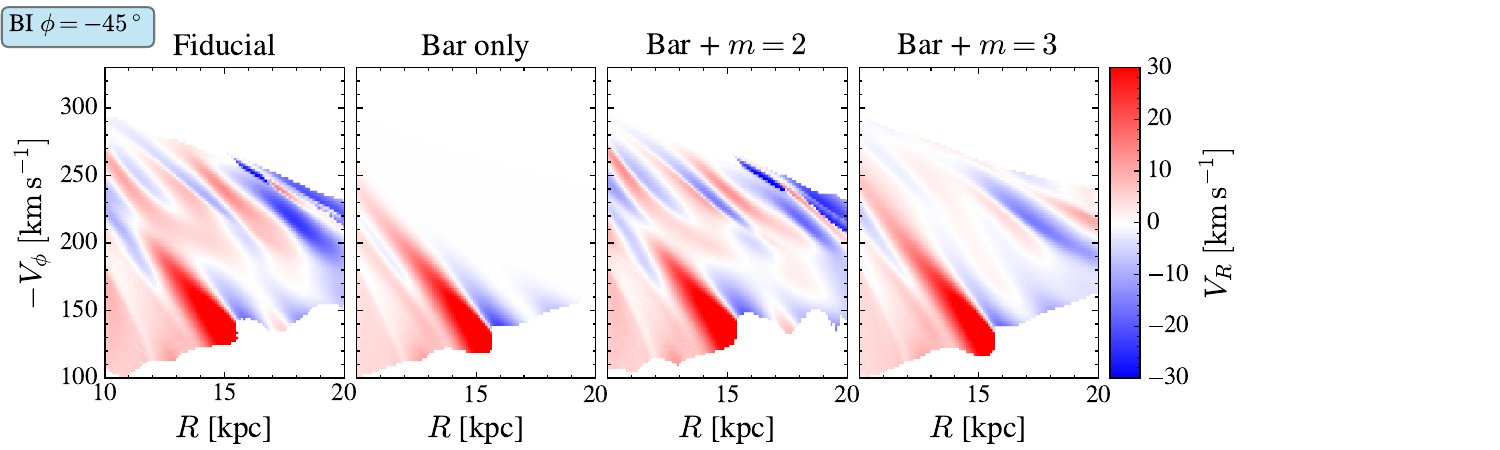}
\caption{Same as Fig.~\ref{fig:Asano_Khalil_phi0} but at the azimuth shifted by $-45^\circ$ in the direction of the galaxy rotation.}
\label{fig:ridges_n45}
\end{figure*}

Figures~\ref{fig:ridges_p45} and \ref{fig:ridges_n45} show the same $R$--$V_\phi$ maps of the dynamical models as Fig.~\ref{fig:Asano_Khalil_phi0} but at azimuths shifted by $+45^\circ$ and $-45^\circ$, respectively.
In each figure, the top row shows the maps in the $N$-body model of \citet{Asano2025} while the bottom row shows the maps calculated with the backward integration in \citet{Khalil2025} model.

\end{appendix}

\end{document}